\pdfoutput=1
\documentclass[aps,prd,twocolumn,superscriptaddress,nofootinbib,floatfix]{revtex4-2}

\usepackage{amsmath,amssymb,bm}
\usepackage{graphicx}
\usepackage{xcolor}
\usepackage[normalem]{ulem}
\usepackage[colorlinks=true,linkcolor=blue,citecolor=blue,urlcolor=blue]{hyperref}

\newcommand{\Edelweiss}{\textsc{Edelweiss}}

\begin{document}

\title{Edelweiss: reversible-jump sampling of LISA Galactic binaries with learned residual-conditioned proposals}

\author{Michele Vallisneri}
\affiliation{ETH Zurich, Institute for Particle Physics and Astrophysics,
Wolfgang-Pauli-Strasse 27, 8093 Zurich, Switzerland}

\date{\today}

\begin{abstract}
The Laser Interferometer Space Antenna will resolve thousands of Galactic binaries. Many will overlap in frequency, and their number in any band is not known in advance.
Reversible-jump samplers infer that number jointly with the correlated source parameters, but their birth proposals are inefficient; some codes must be seeded by a separate search.
I present \Edelweiss, a sampler that draws new sources from a simple normalizing flow trained once on single-source simulations and conditioned on the current residual.
The flow proposes frequency and sky position, while the four parameters that enter the signal linearly are drawn from their conditional posterior; Metropolis--Hastings acceptance with the full likelihood corrects for flow and quadrature errors, so the chain samples the exact posterior.
In a laptop-scale proof of principle with up to six binaries near 1~mHz, \Edelweiss\ reproduces Bayes factors computed by direct integration and an independent Hamiltonian Monte Carlo reference. It finds all sources without a preliminary search and explores competing configurations of strongly overlapping sources;
in a two-source benchmark it yields a thousand effective samples in a minute on a GPU and in half an hour on a laptop CPU.
Extended to the full LISA band and to unknown noise, \Edelweiss\ could provide a stand-alone analysis of Galactic binaries; alternatively, its proposal could assist the trans-dimensional samplers of existing pipelines.
\end{abstract}

\maketitle

\section{Introduction}
\label{sec:intro}

The millihertz gravitational-wave sky observed by the Laser Interferometer Space Antenna (LISA) \cite{Amaro-Seoane2017lisa,Colpi2024redbook} will be populated by a variety of sources, including tens of millions of compact binaries in the Milky Way, mostly double white dwarfs \cite{Nelemans2001population,Ruiter2010foreground,Korol2017prospects,Lamberts2019predicting}.
Thousands of these will be individually resolvable after the first years of observation \cite{Colpi2024redbook,Littenberg2020global,Lackeos2023radler}, while the rest will form a confusion foreground that dominates instrument noise between a fraction of a millihertz and a few millihertz \cite{Timpano2006characterizing,Karnesis2021characterization}.

In the LISA band, the gravitational waveform from each Galactic binary (GB) is a nearly monochromatic, slowly chirping sinusoid, amplitude-modulated and Doppler-shifted by LISA's orbital motion, so each GB occupies a narrow cluster of Fourier bins.\footnote{This ignores eccentricity, which is expected to occur rarely~\cite{Willems2007eccentric,Hellstrom2025formation,Rajamuthukumar2025triple} and is discussed in~\cite{Tiwari2026eccentric,Seto2001periastron}.} The density of resolvable GBs estimated in \cite{Cravioglio2026} implies that, on average, a GB will overlap in frequency with $\sim 0.5$--$1.0$ others for central frequencies between 1 and 10 mHz (roughly independent of dataset length), and that it will belong to a cluster of 1--5 overlapping resolvable sources for 1 year of LISA data, and of 6--35 for 4 years. Other sources, such as massive black-hole binary inspirals and extreme mass-ratio inspirals, will also overlap with GBs, although less severely \cite{Littenberg2023prototype,Strub2024global,Khukhlaev2025crosstalk}.

Thus, characterizing resolvable GBs will require a complex joint solution, with the additional complications that the number of GBs in any band is unknown a priori, and that the level and structure of instrument noise and GB-confusion noise must largely be inferred from the data \cite{Robson2017foreground,Edwards2020nonstationary,Digman2022timevarying,Baghi2023unknown,Littenberg2023prototype}. This is the LISA \emph{global-fit problem} (see, e.g., \cite{Littenberg2023prototype,Strub2024global,Katz2025erebor,Deng2025modular}), which has been addressed with reversible-jump Markov chain Monte Carlo (RJMCMC) \cite{Green1995rjmcmc,Hastie2012model}, arguably the natural Bayesian tool for posteriors over models of different dimension.

Umst\"atter \textit{et al.} \cite{Umstatter2005confusion,Umstatter2005bayesian} were the first to apply RJMCMC to LISA source confusion, using idealized sinusoidal waveforms. Cornish and Crowder implemented (non-RJ) MCMC for simulated LISA data \cite{Cornish2005mcmc}, maximizing the likelihood over the four amplitude parameters with the $\mathcal{F}$-statistic \cite{Jaranowski1998data}, and were later able to resolve a full Galactic population band by band \cite{Crowder2007solution}. In the Mock LISA Data Challenges \cite{Arnaud2007mldc1,Babak2008mldc2,Babak2008mldc3,Babak2010mldc4}, GB analysis was addressed with $\mathcal{F}$-statistic template-bank searches \cite{Prix2007fstat,Whelan2010fstat,Blaut2010mldc} and Bayesian samplers \cite{Stroeer2007inference,Cornish2007tests,Stroeer2009rjmcmc}.
RJMCMC on LISA time-delay-interferometry (TDI) data scaled up from a few sources \cite{Stroeer2009rjmcmc} to more than \(10^4\) across independently analyzed frequency bands \cite{Littenberg2011detection}.
Cornish and Littenberg \cite{Cornish2007tests} introduced the fast/slow decomposition of the GB response used by most later codes, including the one described here.

Several trans-dimensional GB fits are now being developed within the LISA science-ground-segment effort \cite{Colpi2024redbook}. GBMCMC \cite{Littenberg2020global}, a component of GLASS \cite{Littenberg2023prototype}, can build time-evolving source catalogs and has been applied to the LISA Data Challenges \cite{Baghi2022ldc,Lackeos2023radler}. The GPU-accelerated Erebor pipeline \cite{Katz2025erebor} is built on the Eryn ensemble sampler \cite{Karnesis2023eryn}. The samsara and samsara++ samplers \cite{Astorino2026samsara,ValbusaDallArmi2026samsara} use continuous-time birth--death processes. Demasi and Del Pozzo \cite{Demasi2026smc} explore trans-dimensional sequential Monte Carlo with Hamiltonian moves. Other pipelines first locate sources and then sample them at a fixed number using Gaussian-process surrogates and genetic algorithms \cite{Strub2022gpr,Strub2023genetic,Strub2024global}, particle-swarm and $\mathcal{F}$-statistic searches \cite{Zhang2021pso,Zhang2022network,Gao2023fast,Gao2024simultaneous,Deng2025modular}, or template banks and time--frequency methods, as developed for the TianQin and Taiji missions \cite{Lu2023mldc,Du2025taiji}. In general, source catalogs built from trans-dimensional samples must resolve the source label-switching ambiguity \cite{Stephens2000label,Jasra2005label,Buscicchio2019label,Johnson2025petra}.

The efficiency of an RJMCMC algorithm rests on its proposals, especially so for the ``birth'' of a new source in the transition from $k$- to $(k+1)$-source models. The GB likelihood is extremely peaked in frequency and sky position, so a new source drawn from the prior is rarely accepted. Existing samplers build birth proposals from data-driven maps of the $\mathcal{F}$-statistic \cite{Littenberg2020global}, from the output of earlier analyses \cite{Littenberg2011detection,Littenberg2020global,Lackeos2023radler}, from adaptive tempered ensembles \cite{Karnesis2023eryn,Katz2025erebor}, and from excess residual power combined with matched-filtering amplitudes and phases \cite{ValbusaDallArmi2026samsara}. The $\mathcal{F}$-statistic exploits the structure of binary signals: four of the source parameters (amplitude, inclination, polarization, and initial phase) enter the detector response linearly, through two complex polarization amplitudes that can be optimized analytically \cite{Jaranowski1998data,Cornish2005mcmc}, or even marginalized, as performed in ground-based searches for continuous waves \cite{Prix2009targeted,Whelan2014coordinates}.

Elsewhere in gravitational-wave data analysis, neural posterior estimation (NPE) with normalizing flows \cite{Rezende2015variational,Papamakarios2021normalizing} has been applied to produce amortized, nearly instantaneous posteriors for compact-binary coalescences \cite{Green2020autoregressive,Green2021complete,Dax2021realtime}. Importance sampling with the exact likelihood corrects those posteriors and measures their quality \cite{Dax2023neural}. Flows can also accelerate stochastic samplers, providing adaptive MCMC and nested-sampling proposals \cite{Gabrie2022adaptive,Wong2023flowmc,Wong2023jim,Williams2021nessai}.

For LISA GBs specifically, unconditional flows have been fit to GB posterior samples and to Galaxy population models \cite{Korsakova2024neural}, with suggested use as MCMC proposals and priors, and as a compact catalog format.
Delmond \textit{et al.} demonstrate normalizing-flow NPE of all parameters for single GBs and GB pairs \cite{Delmond2026npe}.
Sasli \textit{et al.} adopt flows retrained online on chain samples as birth proposals for RJMCMC \cite{Sasli2026learned}, find that they match the target well only once the chain has equilibrated, and speculate that \emph{data}-informed proposals may do better. 
Sartor and Mentasti use flow matching to learn the joint posterior of a fixed number of GBs, from 2 to 16, in frequency bands between 0.1 and 16~mHz; their accuracy degrades as sources are added \cite{Sartor2026joint}.
Going beyond RJMCMC, SlotFlow-GB \cite{Houba2026slotflowgb} (built on SlotFlow \cite{Houba2025slotflow}) is an end-to-end neural-network pipeline that estimates the number of GBs and produces marginal posteriors for each source.
Liang \textit{et al.} \cite{Liang2026foreground} train a flow to approximate the posterior for the number of GBs above a specified SNR threshold in a 32-bin band of Taiji data, then obtain fixed-$k$ models by $\mathcal F$-statistic search and nested sampling, and select the most credible $k$ by Bayesian evidence.
Srinivasan \textit{et al.} bypass the global fit altogether, estimating GB population parameters directly with simulation-based inference on the raw data \cite{Srinivasan2025sbi}.
Other recent contributions formalize the consistent fit of resolved GBs and GB population parameters \cite{Toubiana2026population,Criswell2026population,Renzini_inprep}; these provide priors for the number and parameters of resolved GBs, and set the level of confusion noise.

In this article I introduce \Edelweiss, a trans-dimensional GB sampling scheme that exploits residual-informed single-GB NPE, frequency-space heterodyning \cite{Cornish2007tests}, and the linear-amplitude structure of the signal to produce efficient RJ proposals.
At any point in the exploration of the trans-dimensional posterior, the question of where an extra source could be placed can be answered by feeding the current residual (data minus currently modeled sources) to a conditional normalizing flow trained only on single-source simulations, and sampling globally from parameter space rather than evolving existing parameters locally or referencing the past states of the chain.
The answer will necessarily be tentative, but it is fine as a proposal adjudicated by Metropolis--Hastings acceptance. The same proposal distribution also informs ``death'' and ``replace'' moves.

The accuracy of the flow is limited by network capacity and by the interference of other sources that are not included in its training: these limitations reduce the efficiency of RJMCMC, but do not affect its correctness.
I simplify the task of the flow and improve its performance by using it to sample only the intrinsic parameters (central GB frequency and sky position), and then drawing the extrinsic parameters (amplitude, inclination, polarization, and phase) from a discretization of their conditional posterior, using the $\mathcal{F}$-statistic decomposition of the likelihood.
Furthermore, I train the flow only on GB frequencies within one bin of width $1/T$, and exploit the approximate translational symmetry of GB signals to use the flow across the (small) analysis band.
In practice, an \Edelweiss\ proposal consists of first drawing a bin with weights that approximate the marginal bin likelihood, then sampling the within-bin frequency and the sky position, and finally sampling the amplitudes conditionally on those.

This article describes a laptop-scale prototype of \Edelweiss, tested on datasets of up to six sources in a small frequency band near 1~mHz (where GBs have narrow bandwidth), with one year of observation, known stationary Gaussian instrument noise, and a small fixed frequency derivative.
The GPU-ready implementation uses JAX \cite{Bradbury2018jax} and FlowJAX \cite{Ward2024flowjax}, with $A$ and $E$ TDI waveforms from JAXGB \cite{Bayle2026jaxgb}.
The \Edelweiss\ code, the trained flow, and the scripts that produce the figures and tables of this article are available on request and will be released with the published article. All data are simulated, and the scripts regenerate them from fixed random seeds.

I validate the sampler against exact Bayes factors and prior recovery and against an independent fixed-dimension Hamiltonian Monte Carlo reference \cite{Hoffman2014nuts,Phan2019numpyro}.
In two datasets with six sources, including one where four sources merge into a single spectral feature, the sampler recovers every isolated source and weighs the competing configurations of merged sources. 
Drawing frequency and sky position from the flow finds sources in up to 60 times fewer iterations than drawing them from the prior. For two overlapping sources, measured iteration costs and autocorrelation times imply that computing 1\,000 effective samples for the intrinsic source parameters takes under a minute on an A100 GPU, and about half an hour on a laptop CPU.
\Edelweiss\ is lightweight; it captures sources without a dedicated search phase, and mixes between states with different source numbers.
I consider it a promising concept for the LISA global fit, either in a more developed future version, or as a drop-in component in established pipelines.

In Secs.~\ref{sec:model}--\ref{sec:diagnostics} of this article I describe the data and signal model (Sec.\ \ref{sec:model}), the treatment of extrinsic parameters (Sec.\ \ref{sec:extrinsic}), the intrinsic-parameter flow (Sec.\ \ref{sec:flow}), the trans-dimensional sampler (Sec.\ \ref{sec:rjmcmc}), and the estimates of source counts and per-source errors (Sec.\ \ref{sec:diagnostics}).
In Sec.~\ref{sec:validation} I report on validation tests and in Sec.~\ref{sec:efficiency} on efficiency and computing time.
Throughout all these sections, the reader uninterested in mathematical details may rely on the first paragraph alone as a self-sufficient qualitative summary.
In Sec.~\ref{sec:discussion} I compare \Edelweiss\ with related methods, discuss its limitations, and outline the roadmap to full LISA GB fits. In the Appendix I derive the density of the discretized extrinsic proposal.

\section{Signal model and likelihood}
\label{sec:model}

As a proof of principle, I analyze a small data segment of 128 frequency bins of LISA data near 1~mHz, large enough to contain several overlapping GB waveforms. The data are represented as the second-generation TDI observables $A$ and $E$ \cite{Prince2002lisa,Tinto2021tdi}, with Gaussian noise of known, fixed magnitude.
The sources are JAXGB waveforms \cite{Bayle2026jaxgb}, tapered and heterodyned to a fixed bin so that the likelihood is smooth in the GB frequency $f_0$. Each source has seven parameters ($\dot f$ is fixed): I take isotropic sky and orientation priors, $f_0$ uniform over the 64 bins at the center of the segment to avoid losing signal tails, and uniformly distributed amplitudes corresponding to sky-averaged signal-to-noise ratios (SNRs) between 5 and 15.

\paragraph*{Waveform and response.}
A GB is described by eight parameters: frequency $f_0$ and its derivative $\dot f$ at the start of the observation, sky position (equatorial right ascension $\alpha$ and declination $\delta$), amplitude $A$, polarization angle $\psi$, inclination $\iota$, and initial phase $\varphi_0$. JAXGB \cite{Bayle2026jaxgb} evaluates the slowly varying part of the LISA response on a coarse time grid, Fourier-transforms it and heterodynes it to the source frequency $f_0$ \cite{Cornish2007tests}, returning the TDI channels \cite{Tinto2021tdi} in fractional frequency on a few tens of bins around $f_0$, for the equal-arm orbital model implemented in LISA Orbits \cite{Bayle2025lisaorbits}. I use only the quasi-orthogonal channels $A$ and $E$ \cite{Prince2002lisa}, since at 1~mHz the T channel carries $\sim10^{-6}$ of the signal power.

With an observation time $T = 1$ year, one bin spans $1/T\simeq31.7$~nHz; at 1~mHz the orbital Doppler and amplitude modulations spread 99\% of a source's power over $\pm7$ bins of $f_0$. 
The JAXGB waveform incorporates a time-domain Tukey window \cite{Harris1978use} with taper fraction 0.1, to suppress the $1/\Delta k^2$ spectral-power leakage of a rectangular window. With the taper, the 64 bins centered on $f_0$ contain all but $10^{-5}$ of the signal power. I fix the JAXGB heterodyning bin at the center of the data segment (rather than $f_0$ for each source), so the likelihood is smooth in $f_0$.

\paragraph*{Noise and likelihood.}
Instrument noise is taken to be stationary, Gaussian, and uncorrelated between $A$ and $E$, with equal-arm power spectral densities from the LISA science requirements \cite{LISAScird2018}, scaled by the mean square of the taper, which multiplies noise and signal alike. I divide each Fourier coefficient by its noise standard deviation (\emph{whitening}), so that the real and imaginary parts of the noise in each bin are independent with unit variance; I neglect the correlations that the taper introduces between neighboring bins.\footnote{For locally white noise, the correlation coefficient is $\langle w^2(t)\,e^{-2\pi i\Delta k\,t/T}\rangle/\langle w^2\rangle\simeq-0.066$ at $\Delta k=1$, and it decays slowly (to $-0.059$ at $\Delta k=4$). All simulated noise in this paper is drawn independently in each bin, so Eq.~\eqref{eq:lnl} is the exact likelihood of the simulated data. For truly tapered noise it is an approximation that could be removed by whitening with the full covariance.} Thus, the data $d$ are the whitened $A$ and $E$ coefficients on 128 bins starting at bin 31\,494 ($f\simeq0.998$~mHz), which I number 0--127. For $k$ sources with parameters $\theta_1,\dots,\theta_k$,
\begin{equation}
\begin{aligned}
d&=\sum_{i=1}^k h(\theta_i)+n,\\
\ln L(\theta_1,\dots,\theta_k)&=-\frac12\Big\lVert d-\sum_{i=1}^k h(\theta_i)\Big\rVert^2,
\end{aligned}
\label{eq:lnl}
\end{equation}
up to a constant, where $\lVert\cdot\rVert$ is the Euclidean norm over bins and channels; the optimal SNR of a source is $\rho=\lVert h\rVert$. With the real inner product $\langle a| b\rangle=\mathrm{Re}\sum a\,\bar b$, subtracting a template $h$ from a residual $r$ changes the log-likelihood by
\begin{equation}
\Delta\ln L(h;r)=\tfrac12\lVert r\rVert^2-\tfrac12\lVert r-h\rVert^2=\langle r| h\rangle-\tfrac12\lVert h\rVert^2 ,
\label{eq:dlnl}
\end{equation}
so a template that matches a source of SNR $\rho$ gains about $\rho^2/2$.

\paragraph*{Priors.}
\label{sec:priors}
I fix $\dot f=5\times10^{-18}$~Hz\,s$^{-1}$, which over one year shifts the frequency by 0.005 bins, too little to measure at 1~mHz. The seven free parameters $\theta=(f_0,\alpha,\delta,A,\iota,\psi,\varphi_0)$ have independent priors:
\begin{itemize}
\item $f_0$ uniform over the central $M=64$ bins of the data segment (the \emph{analysis band}, bins 32--95);
\item sky position and orientation are isotropic (uniform $\alpha$ and $\sin\delta$, $\cos\iota$ uniform on $[-1,1]$, $\psi$ on $[0,\pi)$, $\varphi_0$ on $[0,2\pi)$);
\item $A$ is uniform over the range that gives $\rho=5$--15 at the root-mean-square sensitivity over sky position and orientation. Sources drawn from this prior have SNRs of roughly 3--21.
\end{itemize}
In the RJMCMC sampler, the number of sources $k$ is uniform on $\{0,\dots,K_{\max}\}$.

\section{Intrinsic and extrinsic parameters}
\label{sec:extrinsic}

The LISA response to a GB is linear in two complex polarization amplitudes, which are trigonometric functions of GB inclination, polarization, and phase, scaled by GB amplitude \cite{Jaranowski1998data,Krolak2004optimal}. In this context, these four parameters are called \emph{extrinsic}, in contrast to the \emph{intrinsic} parameters (here $f_0$, $\alpha$, and $\delta$) that describe the evolution of signal phase.\footnote{In ground-based compact-binary analyses, \emph{extrinsic} parameters are those that relate the source to the detector (distance, sky position, orientation, and time and phase of coalescence), so sky position is extrinsic there; here the division follows the linear structure of the signal.} The linear structure makes it possible to marginalize the single-GB likelihood semi-analytically over the extrinsic parameters. Furthermore, the single-GB Bayesian posterior conditioned on the intrinsic parameters consists of a Gaussian likelihood in the linear amplitudes multiplied by the prior, so it can be evaluated by fast quadrature and sampled with known density. Thus in \Edelweiss\ I reserve simulation-based inference for the harder intrinsic sector of parameter estimation, and use the linear structure to handle the extrinsic parameters.

\paragraph*{Linear structure of the signal.}
Frequency evolution and direction set the response to each polarization; amplitude, orientation, and phase set the two polarization amplitudes. Hence
\begin{equation}
h(\theta)=c_+(\xi)\,H_+(\lambda)+c_\times(\xi)\,H_\times(\lambda),
\label{eq:linear}
\end{equation}
where $\lambda=(f_0,\alpha,\delta)$ and $\xi=(A,\chi,\psi,\varphi_0)$, with $\chi=\cos\iota$, collect the intrinsic and extrinsic parameters; the $H_{+,\times}$ are the whitened responses to an edge-on source of unit amplitude with $\varphi_0=0$ and $\psi=\pi/2$ or $3\pi/4$ (i.e., to linearly polarized $+$ and $\times$ waves), and
\begin{equation}
\begin{aligned}
c_+&=e^{-i\varphi_0}\left(A_+\cos2\psi+iA_\times\sin2\psi\right),\\
c_\times&=e^{-i\varphi_0}\left(A_+\sin2\psi-iA_\times\cos2\psi\right),
\end{aligned}
\label{eq:camp}
\end{equation}
with $A_+=-A(1+\chi^2)$ and $A_\times=-2A\chi$. Equation~\eqref{eq:linear} reproduces the JAXGB response to a relative accuracy of $5\times10^{-16}$.
The extrinsic parameters enter only through the four real amplitudes $x=(\mathrm{Re}\,c_+,\mathrm{Im}\,c_+,\mathrm{Re}\,c_\times,\mathrm{Im}\,c_\times)$, as in the $\mathcal F$-statistic \cite{Jaranowski1998data}.

The alternative circular amplitudes \cite{Whelan2014coordinates}
\begin{equation}
\begin{aligned}
c_{\rm L}&=c_++ic_\times=-A(1+\chi)^2e^{i(2\psi-\varphi_0)},\\
c_{\rm R}&=c_+-ic_\times=-A(1-\chi)^2e^{-i(2\psi+\varphi_0)}
\end{aligned}
\end{equation}
make two properties manifest: first, the map $(\psi,\varphi_0)\to(\psi+\pi/2,\varphi_0+\pi)$ leaves both amplitudes unchanged, so every posterior has two identical copies in $(\psi,\varphi_0)$; second, at $\chi=\pm1$ one circular amplitude vanishes and only one combination of $\psi$ and $\varphi_0$ is measurable (which is the face-on degeneracy of $\psi$ and $\varphi_0$).

\paragraph*{Extrinsic marginal likelihood.}
At fixed intrinsic parameters $\lambda$, the amplitudes $c_{+,\times}$ of Eq.~\eqref{eq:camp} are proportional to $A\,e^{-i\varphi_0}$, so Eq.~\eqref{eq:linear} can be written $h=a\,e^{-i\varphi_0}h_{\rm ref}(\chi,\psi)$, where $a=A/A_{\rm ref}$ with $A_{\rm ref}=10^{-22}$, and
\begin{equation}
h_{\rm ref}(\chi,\psi)=\mathbf c_{\rm ref}^{\sf T}\,\mathbf H
\end{equation}
is the whitened template of a reference source with $A=A_{\rm ref}$ and $\varphi_0=0$, with $\mathbf H=(H_+,H_\times)$ and $\mathbf c_{\rm ref}=(c_+,c_\times)$ evaluated at $\xi=(A_{\rm ref},\chi,\psi,0)$. Against a residual $r$, Eq.~\eqref{eq:dlnl} becomes
\begin{equation}
\Delta\ln L=a\lvert z\rvert\cos(\varphi_0+\arg z)-\tfrac12a^2\rho_{\rm ref}^2,
\label{eq:dlnl-phase}
\end{equation}
with $z=\sum r\,\overline{h_{\rm ref}}$ and $\rho_{\rm ref}^2=\lVert h_{\rm ref}\rVert^2$. Here $\rho_{\rm ref}$ is the SNR of the reference source, and $a\rho_{\rm ref}$ that of $h$. The average of $e^{\kappa\cos(\varphi_0-\mu)}$ over a uniform $\varphi_0$ is the modified Bessel function $I_0(\kappa)$, so the likelihood ratio averaged over the extrinsic prior $\pi_e$ is
\begin{equation}
Z_e(\lambda;r)=\Big\langle e^{-\frac12a^2\rho_{\rm ref}^2}\,I_0\big(a\lvert z\rvert\big)\Big\rangle_{a,\chi,\psi}.
\label{eq:ze}
\end{equation}
I call $Z_e$ the \emph{extrinsic marginal likelihood}; it is the analog of the $\mathcal B$-statistic \cite{Prix2009targeted} for the prior adopted here. With the overlaps $\mathbf z=(z_+,z_\times)$, $z_X=\sum r\,\overline{H_X}$, and the $2\times2$ Gram matrix $G_{XY}=\sum\overline{H_X}H_Y$, where $X,Y\in\{+,\times\}$, the definitions of $z$ and $\rho_{\rm ref}^2$ become
\begin{equation}
z=\mathbf c_{\rm ref}^{\dagger}\mathbf z,\qquad \rho_{\rm ref}^2=\mathbf c_{\rm ref}^{\dagger}G\,\mathbf c_{\rm ref} .
\label{eq:zrho}
\end{equation}
Only $\mathbf c_{\rm ref}$ depends on $(\chi,\psi)$, so computing the likelihood for each $\lambda$ needs only two template evaluations ($H_+$ and $H_\times$); the three-dimensional average of Eq.\ \eqref{eq:ze} requires only scalar arithmetic. I compute it by Gauss--Legendre quadrature in $a$ and $\chi$ and by the midpoint rule in $\psi$, which converges exponentially for an analytic periodic integrand \cite{Trefethen2014trapezoidal}; the two-fold symmetry restricts $\psi$ to $[0,\pi/2)$. With $32\times32\times40$ nodes in $(\chi,\psi,a)$, $\ln Z_e$ converges to within $10^{-3}$ at $\rho\approx9$, and agrees with a brute-force four-dimensional integral to $10^{-2}$.

\paragraph*{Conditional draws with exact density.}
\label{sec:extdraw}
The integrand of Eq.\ \eqref{eq:ze} yields the conditional posterior $p(\xi|\lambda,r)\propto e^{\Delta\ln L}\pi_e(\xi)$. Given $(a,\chi,\psi)$, the conditional distribution of the phase follows the von Mises distribution,
\begin{equation}
\mathrm{vM}(\varphi;\mu,\kappa)=\frac{e^{\kappa\cos(\varphi-\mu)}}{2\pi I_0(\kappa)},\qquad
\mu=-\arg z,\quad \kappa=a\lvert z\rvert ,
\end{equation}
which is uniform for $\kappa=0$ and approaches a Gaussian of width $\kappa^{-1/2}$ for large $\kappa$. I draw from a discretized version of the conditional:
\begin{enumerate}
\item choose a quadrature cell $\nu$ with probability $P_\nu$ proportional to its contribution to Eq.~\eqref{eq:ze};
\item draw $(\chi,\tilde\psi,a)$ uniformly within the cell, with $\tilde\psi\in[0,\pi/2)$;
\item draw $\tilde\varphi\sim\mathrm{vM}(-\arg z_\nu,\,a\lvert z_\nu\rvert)$ exactly \cite{Best1979efficient}, where $z_\nu$ is the overlap $z=\mathbf c_{\rm ref}^\dagger\mathbf z$ of Eq.~\eqref{eq:zrho} evaluated at the cell's quadrature node;
\item map $(\tilde\psi,\tilde\varphi)\to(\tilde\psi+\pi/2,\tilde\varphi+\pi\bmod2\pi)$ with probability $1/2$.
\end{enumerate}
Every $\xi$ in the prior support arises from exactly one cell and one choice in step 4, so the density of this procedure is
\begin{equation}
\begin{split}
\ln q_e(\xi|\lambda,r)={}&-\ln2+\ln P_\nu-\ln V_\nu\\
&+\ln\mathrm{vM}\big(\tilde\varphi;-\arg z_\nu,\,a\lvert z_\nu\rvert\big),
\end{split}
\label{eq:qe}
\end{equation}
with $V_\nu$ the volume of cell $\nu$ and $(\tilde\psi,\tilde\varphi)$ the point folded into $\tilde\psi\in[0,\pi/2)$ (see the Appendix). The acceptance ratios of Sec.~\ref{sec:rjmcmc} will use Eq.~\eqref{eq:qe}, not the continuous conditional, so quadrature error affects the efficiency of the sampler but not its target. As numerical checks, I verify that $\mathbb E_{q_e}[\pi_e/q_e]=1$ and that $\mathbb E_{q_e}[e^{\Delta\ln L}\pi_e/q_e]$ reproduces $Z_e$.

\paragraph*{\texorpdfstring{$\mathcal F$}{F}-statistic evidence.}
\label{sec:fstat}
Replacing $\pi_e$ by a flat prior on the four real amplitudes $x$ makes the extrinsic integral Gaussian, since $\Delta\ln L$ is quadratic in $x$:
\begin{equation}
\ln Z_F(\lambda;r)=\tfrac12\,\mathbf z^\dagger G^{-1}\mathbf z-\ln\det G+\text{const},
\label{eq:zf}
\end{equation}
with $\mathbf z$ and $G$ as in Eq.~\eqref{eq:zrho}. The first term in Eq.\ \eqref{eq:zf} is the $\mathcal F$-statistic, the maximum of $\Delta\ln L$ over $x$ \cite{Jaranowski1998data,Cornish2005mcmc}, while $Z_F$ is proportional to the likelihood integrated over $x$ with respect to a flat measure, with arbitrary normalization \cite{Prix2009targeted}. Although not a marginal likelihood under the prior of Sec.~\ref{sec:model}, $Z_F$ is a cheap, closed-form proxy as a function of the intrinsic parameters $\lambda$. In Sec.~\ref{sec:rjmcmc} I adopt $Z_F$ to propose frequency bins; its normalization cancels in the bin probabilities.

\section{Neural posterior estimation of the intrinsic parameters}
\label{sec:flow}

I develop a simple normalizing flow to approximate the single-GB frequency and sky-position Bayesian posterior, marginalized over the extrinsic parameters, and conditioned on a 64-bin \emph{flow window} of data. I train the flow on simulations of a single GB in Gaussian noise; I limit the variety of signal shapes seen by the network by restricting $f_0$ to within half a bin of the window center, while all other intrinsic and extrinsic parameters are sampled over their priors. The full range of sources in the band can be analyzed by presenting a shifted window to the flow.
In \Edelweiss\ I propose RJMCMC moves by picking a bin and using the flow to draw intrinsic parameters, while extrinsic parameters are drawn as in Sec.\ \ref{sec:extrinsic}.
I validate the flow using importance reweighting, finding a median effective sample fraction of 0.34 and demonstrating that reweighted posteriors are calibrated in all seven parameters.

\paragraph*{Training objective.}
In amortized NPE, a normalizing flow is trained to provide an approximation $q_\phi(\lambda| d)$ to the conditional density, with $\phi$ the weights, by minimizing the loss
\begin{equation}
\mathcal L(\phi)=\mathbb E_{\theta\sim\pi,\;d\sim p(d|\theta)}\big[-\ln q_\phi(\lambda| d)\big]
\label{eq:npeloss}
\end{equation}
over $\phi$, approximating the expectation value as a sum over parameters $\theta$ and simulated datasets $d$ \cite{Papamakarios2021normalizing,Green2020autoregressive}. 
The loss is minimized by the true posterior $p(\lambda| d)$, given that 
$\mathcal L(\phi)=\mathcal L_\star+\mathbb E_d\big[\mathrm{KL}\big(p(\cdot| d)\,\Vert\,q_\phi(\cdot| d)\big)\big]$, with $\mathcal L_\star=\mathbb E[-\ln p(\lambda| d)]$.
Since the simulations vary all components of $\theta$ but the flow estimates only the intrinsic parameters $\lambda$, $q_\phi$ approximates the extrinsic-marginalized posterior
\begin{equation}
p(\lambda| d)=\frac{\pi(\lambda)\,Z_e(\lambda;d)}{Z(d)},\qquad Z(d)=\int\pi(\lambda)Z_e(\lambda;d)\,d\lambda.
\label{eq:plam}
\end{equation}
Thus the network needs to model only three dimensions instead of seven, and does not need to represent the periodicity and two-fold symmetry of $(\psi,\varphi_0)$, nor the face-on degeneracy.

\paragraph*{Translation in frequency.}
In training, $f_0$ lies within half a bin of the center of the 64-bin window; the flow returns the offset $\delta f_0$ from the center, as well as the GB sky position.
The flow can be reused across the band because the signal is nearly invariant under translations in frequency: shifting $f_0$ by an integer number of bins shifts the Fourier pattern of the source by that very number, and changes its shape only through the Doppler spread, by $3\times10^{-5}$ per bin.
Recomputing waveforms across the band shows mismatches smaller than $\sim10^{-6}$.
The statistics of whitened noise are likewise translation invariant.
In inference, I first choose a bin $m$, and then feed the flow with the 64-bin flow window $y_m(d)$ centered on $m$. If there is no source in the neighborhood, the data do not resemble the training example and the resulting proposal is poor, but Metropolis--Hastings acceptance ensures that the sampler of Sec.~\ref{sec:rjmcmc} remains correct. 

\paragraph*{Architecture and training.}

The flow coordinates are $s=(2\,\delta f_0,\ \alpha/\pi-1,\ \sin\delta)\in(-1,1)^3$, with $\delta f_0\in(-\frac12,\frac12)$ the offset of $f_0$ from the window center in bins. The prior is uniform in $s$, with density $2^{-3}$ within a bin and $2^{-3}/M$ over the band.
From here on, I write every density of source parameters with respect to $d\mu=d\#(m)\,d^3s\,da\,d\chi\,d\psi\,d\varphi_0$, with $m$ the bin index and $d\#(m)$ the counting measure on the $M$ bins of the band. This applies to $\pi$, $\pi_e$, $q_\phi$, $q_e$ of Eq.~\eqref{eq:qe}, and to $Q$ of Sec.~\ref{sec:rjmcmc}. The prior is uniform in all these coordinates, and ratios of densities need no Jacobians.

\begin{figure*}
\includegraphics[width=\textwidth]{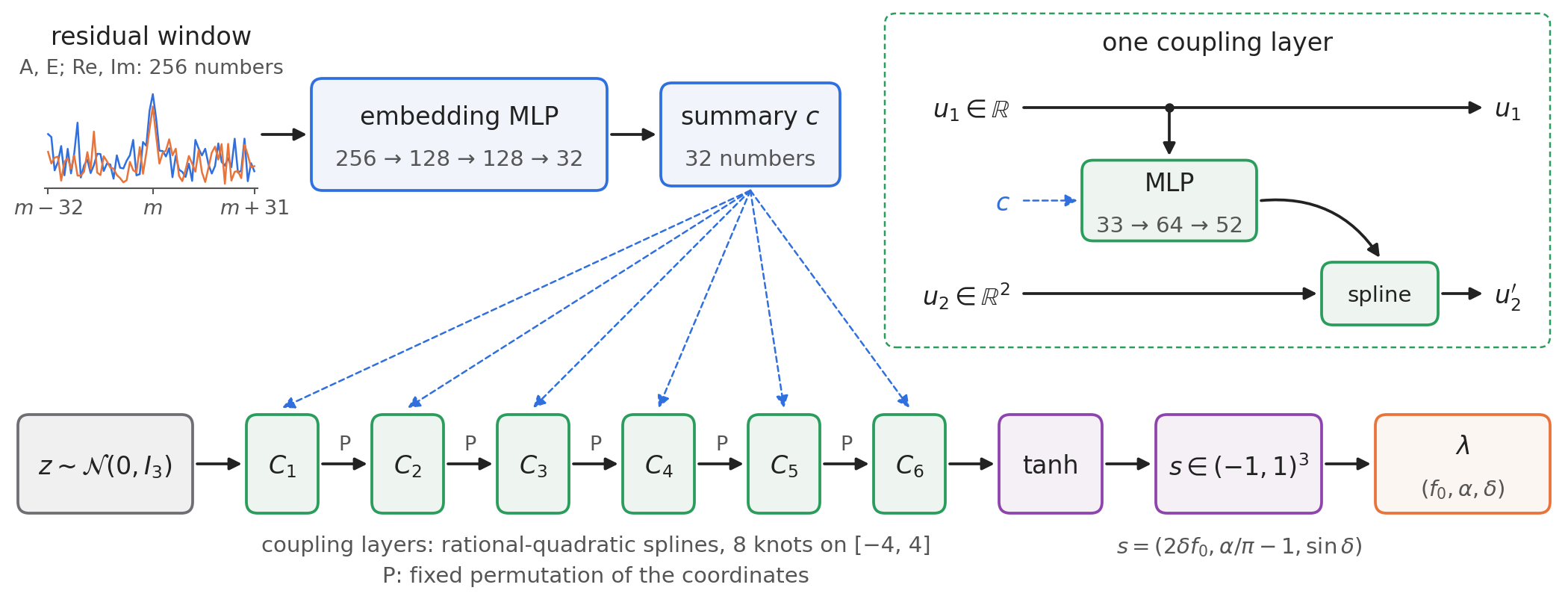}
\caption{Architecture of the conditional normalizing flow $q_\phi(s| y_m)$. Top: the 64-bin window of residual around candidate bin $m$ (as represented by the real and imaginary parts of whitened $A$ and $E$, for 256 real numbers total) is compressed by the embedding network into a 32-number summary $c$. Bottom: a standard-normal base sample filters through six coupling layers conditioned on $c$, then a $\tanh$ transformation onto the prior box $(-1,1)^3$, finally mapping to $\lambda=(f_0,\alpha,\delta)$. Inset: in each coupling layer $C_i$ one coordinate ($u_1$) passes through unchanged; jointly with the data $c$ it also sets the 52 parameters of the monotonic splines that transform the other two coordinates ($u_2$).}
\label{fig:architecture}
\end{figure*}

Flow architecture is shown in Fig.~\ref{fig:architecture}.
The embedding network compresses the real and imaginary parts of the $A$ and $E$ coefficients of the window into 32 real numbers, using a $256\to128\to128\to32$ multilayer perceptron with GELU activations \cite{Hendrycks2016gelu}.
The flow consists of six coupling layers \cite{Dinh2017density} that transform a three-dimensional standard normal to the target posterior. Each layer passes one coordinate unchanged and transforms the other two with monotonic rational-quadratic splines \cite{Durkan2019neural} (with eight knots on $[-4,4]$ and identity outside).
The spline parameters at each layer are computed by a $33\to64\to52$ network from the unchanged coordinate and the data embedding.
Coordinates are permuted between layers, and a final $\tanh$ maps $\mathbb{R}^3$ onto the prior support $(-1,1)^3$.
The network has 86\,872 trainable parameters, 53\,536 of them in the embedding, and is implemented with FlowJAX \cite{Ward2024flowjax} and Equinox \cite{Kidger2021equinox}.

I train embedding and flow together by stochastic gradient descent, minimizing a batched MC approximation to Eq.~\eqref{eq:npeloss}.
I perform $10^5$ training steps with the Adam optimizer \cite{Kingma2015adam}, generating batches of 512 fresh simulations, with learning rate $10^{-3}$, a warm-up, cosine decay, and gradient clipping.
Training takes 36~minutes on an Apple M4 Max laptop CPU, including validation; a step takes 17~ms on the CPU and 6~ms on an NVIDIA A100 GPU. The best validation loss is $-2.922$.
Inference is computationally inexpensive: on CPU, encoding a 64-bin window takes 20~$\mu$s, a single draw or density evaluation 40~$\mu$s, and a batch of 5000 draws 8~ms. (The extrinsic draw and density cost another 55~$\mu$s.) On the GPU, these times are about 10 times shorter.

\paragraph*{Testing the flow.}
\label{sec:reweight}

Resampling the set $\lambda_i\sim q_\phi(\cdot| d)$, $i=1,\dots,N_q$ with the importance weights
\begin{equation}
w_i=\frac{\pi(\lambda_i)\,Z_e(\lambda_i;d)}{q_\phi(\lambda_i| d)}
\label{eq:iw}
\end{equation}
and drawing $\xi$ for each sample from $q_e$ of Eq.~\eqref{eq:qe} yields approximate posterior samples of all seven parameters, provided $q_\phi>0$ across the support of the posterior \cite{Dax2023neural}. The posterior is approximate because importance resampling is exact only as $N_q\to\infty$, and because both $Z_e$ and $q_e$ come from the quadrature of Sec.~\ref{sec:extrinsic}.\footnote{The joint weights $e^{\Delta\ln L(\lambda_i,\xi_i;d)}\pi(\lambda_i)\pi_e(\xi_i)/[q_\phi(\lambda_i|d)\,q_e(\xi_i|\lambda_i,d)]$ would remove the quadrature from the target at almost no extra cost, but I keep Eq.~\eqref{eq:iw} because its ESS measures the accuracy of the flow alone.}
The same weights give the \emph{effective sample size} $\mathrm{ESS}=(\sum_iw_i)^2/\sum_iw_i^2$ \cite{Kong1994sequential}, a measure of flow accuracy that would equal $N_q$ for a perfect flow.
Furthermore, importance sampling provides the estimates
\begin{gather}
Z(d) \simeq N_q^{-1}\sum_i w_i, \label{eq:Zhat} \\
\mathrm{KL}(p\Vert q_\phi)\simeq\sum_i\bar w_i\ln w_i-\ln\hat Z, \label{eq:KLhat}
\end{gather}
with $\bar w_i=w_i/\sum_jw_j$.

\begin{figure*}
\includegraphics[width=0.9\textwidth]{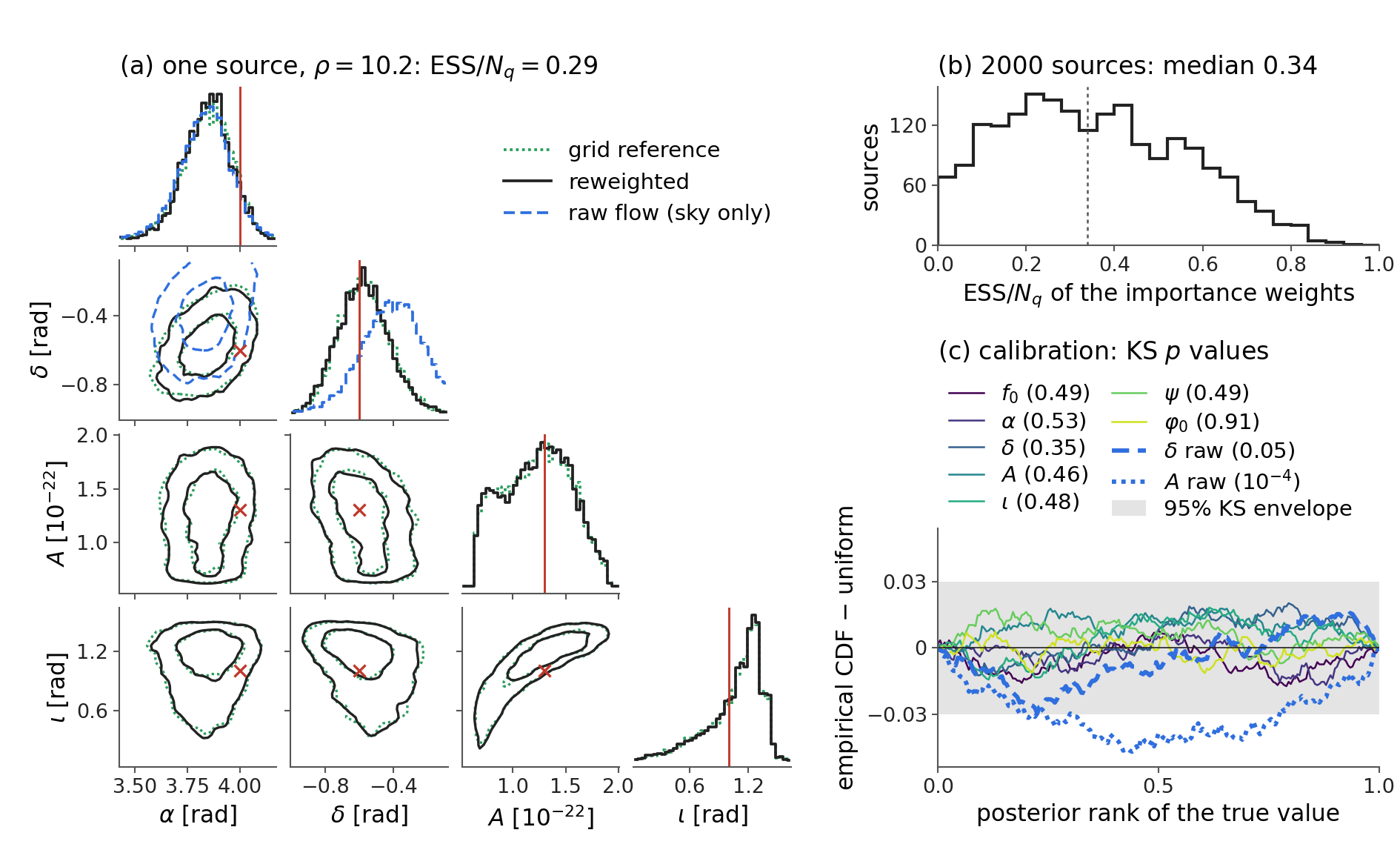}
\caption{Normalizing flow posteriors, before and after reweighting. (a) For a representative source at $\rho=10.2$, the raw flow (dashed blue) is too broad in sky position and shifted in declination; the reweighted samples (black) agree with the grid reference (green dotted) in every parameter, including the correlated $A$ and $\iota$ ($\mathrm{ESS}/N_q=0.29$). Extrinsic parameters are drawn from the discretized conditional of Sec.~\ref{sec:extrinsic}; the grid reference uses the same quadrature. (b) $\mathrm{ESS}/N_q$ for 2\,000 sources drawn from the prior: median 0.34 (dotted), 5th percentile 0.05. (c) Calibration diagnostic for the same sources: empirical distribution function of the posterior rank of the true value, minus its uniform expectation. Calibrated posteriors stay within the 95\% Kolmogorov--Smirnov envelope. Reweighted posteriors pass the test for all seven parameters; without weights, the test fails for amplitude and is marginal for declination. Kolmogorov--Smirnov $p$ values are shown in the plot legend.}
\label{fig:reweighting}
\end{figure*}

Reweighting is used only to validate the flow during training, and in this section to verify the converged network.
In Fig.\ \ref{fig:reweighting} I compare marginal posteriors for a single $\rho = 10.2$ source, as obtained from the raw flow, as reweighted by Eq.\ \eqref{eq:iw}, and as computed independently by evaluating $\pi(\lambda)Z_e(\lambda;d)$ on an adaptively refined grid.
The raw flow is too broad in sky position and shifted in declination; the reweighted samples agree with the grid reference in all seven parameters, with $\mathrm{ESS}/N_q=0.29$. Repeating over 2\,000 sources drawn from the prior, I find that $\mathrm{ESS}/N_q$ has median 0.34 and a fifth percentile of 0.05. This tail consists of sources that lie near the edges of the prior box, and of weak sources with broad, multimodal sky posteriors.

Importance sampling can also be used to estimate the loss floor $\mathcal L_\star$ of Eq.~\eqref{eq:npeloss}, given that $-\ln p(\lambda| d) = -\ln[\pi(\lambda)Z_e(\lambda;d)]+\ln Z(d)$ and that $-\ln p(\lambda_{\rm true}| d)$ moves by about 2~nats between datasets.
Over 200 simulations Eq.\ \eqref{eq:Zhat} gives $-3.74 \pm 0.15$, while the loss of the trained flow is $-2.93 \pm 0.15$, and Eq.~\eqref{eq:KLhat} gives an average $\mathrm{KL}(p\Vert q_\phi)$ of $0.80\pm0.04$ nats. The paired difference $0.81 \pm 0.08$ nats matches this estimate. As expected for the mass-covering forward KL, the flow is broader than the posterior.

The final test assesses posterior calibration. For exact posteriors, the rank of the true value of each parameter among the posterior samples is uniformly distributed over simulated datasets \cite{Cook2006validation,Talts2018sbc}.
Since reweighting corrects any flow that covers the posterior, even an identity flow that returns the prior would pass; the test therefore validates the weights and extrinsic draws rather than the flow.
For 2\,000 sources drawn from the prior I draw 4\,000 flow samples each, and compare the 2\,000 ranks per parameter with the uniform distribution by a Kolmogorov--Smirnov test; see Fig.~\ref{fig:reweighting}c.
All parameters pass with unremarkable $p$ values for unweighted and reweighted samples, except for the unweighted declination (marginal at $p=0.05$) and amplitude ($p=10^{-4}$), biased by errors in the inferred sky positions.

\section{Trans-dimensional sampling}
\label{sec:rjmcmc}

\Edelweiss\ is a reversible-jump MCMC sampler that randomly selects among \emph{birth}, \emph{death}, (single-GB) \emph{replace}, and (single-GB, extrinsic-only) \emph{refresh} moves, with proposals generated by the flow of Sec.\ \ref{sec:flow} with the linear-amplitude extension of Sec.\ \ref{sec:extrinsic}, and accepted with Metropolis--Hastings ratios computed with exact likelihoods (flow densities are also needed for the Hastings factor).
The data given to the flow consist of the current-state residual $d - \sum_i h(\theta_i)$ (with $\{\theta_i\}$ the current GB parameters), or the residual $d - \sum_{i \neq j} h(\theta_i)$ when source $j$ is being moved or removed.
Because the flow can only estimate $f_0$ within a single $1/T$ bin width, a proposed bin is first selected by estimating the evidence for a source in every bin.

\paragraph*{Target and moves.}
The RJMCMC state consists of the source number \(k\leq K_{\max}\) and of an unordered collection of source parameters. For convenience, I represent this collection by a labeled tuple \((\theta_1,\ldots,\theta_k)\), with exchangeable target density
\begin{equation}
\Pi(k,\theta_1,\dots,\theta_k| d)\propto p(k)\,\prod_{i=1}^k\pi(\theta_i)\,L(\theta_1,\dots,\theta_k).
\label{eq:target}
\end{equation}
The labels are bookkeeping devices only and carry no statistical meaning.
The residual $r=d-\sum_ih(\theta_i)$ describes the part of the data not explained by the current state; I write $r_{-j}=r+h(\theta_j)$ for the residual computed without source $j$. Each iteration attempts one of four moves, with fixed probabilities:
\begin{itemize}
\item \emph{birth} (0.25): draw $\theta^*\sim Q(\cdot| r)$ from the residual-conditioned proposal $Q$ and add it;
\item \emph{death} (0.25): remove a source $j$, chosen uniformly;
\item \emph{replace} (0.35): draw $\theta'\sim Q(\cdot| r_{-j})$, and substitute it for $\theta_j$ (note the partial residual);
\item \emph{extrinsic refresh} (0.15): keep $\lambda_j$ and redraw $\xi_j$ from its conditional (see Sec.~\ref{sec:extrinsic}).
\end{itemize}
Removing a real source costs $\Delta\ln L\approx-\rho^2/2$, or about $-50$ at $\rho=10$, so the deletion of a well-resolved source is rarely accepted, and I cannot rely on death plus birth to move the parameters of existing sources. The replace move composes the two without actually visiting the intermediate state.

\begin{figure*}
\includegraphics[width=\textwidth]{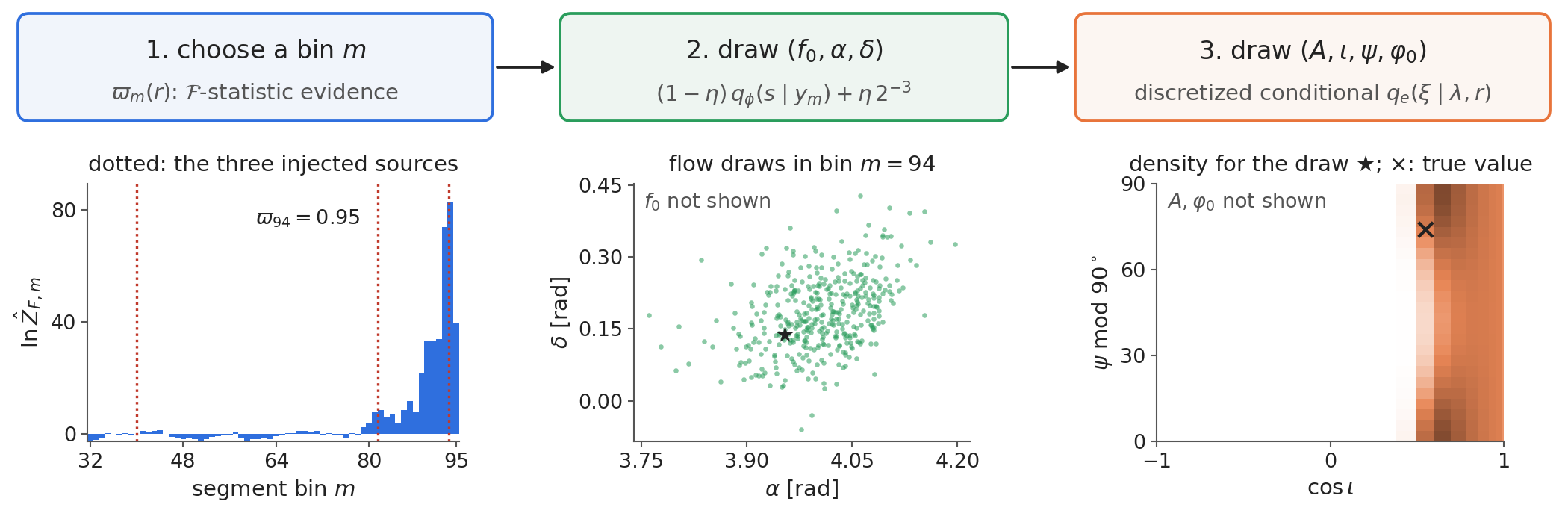}
\caption{The three stages of the \Edelweiss\ proposal $Q$, for a dataset with three sources, with the current state at $k=0$, so that the residual matches the data. Left: $\mathcal F$-statistic evidence [$\ln\hat Z_{F,m}$ of Eq.~\eqref{eq:binw}] relative to its median over the band. The dotted lines show the frequencies of the three sources. The bin probabilities $\varpi_m$ concentrate on the loudest source ($\rho=12.6$; $\varpi_{94}=0.95$, the maximum allowed by the defensive component $\epsilon$). The evidence rises also at the $\rho=7.7$ source, but not at the $\rho=3.2$ source. Middle: normalizing-flow draws of sky position in the chosen bin. Right: probability density of the extrinsic conditional for one flow draw, summed over $A$ and $\varphi_0$, with $\psi$ reduced to $[0^\circ,90^\circ)$ by the two-fold symmetry of Sec.~\ref{sec:extrinsic}. The stripe in $\cos\iota$ brackets the true value ($\times$); its sharp left edge is the upper prior bound on $A$, and the posterior wraps around the $90^\circ$ period of $\psi$.}
\label{fig:proposal}
\end{figure*}

\paragraph*{Proposal.}
The birth/replace proposal is
\begin{equation}
\begin{aligned}
Q(\theta| r)=\varpi_m(r)&\Big[(1-\eta)\,q_\phi\big(s| y_m(r)\big)+\eta\,2^{-3}\Big]\\
\times&\Big[(1-\eta_e)\,q_e(\xi|\lambda,r)+\eta_e\,\pi_e(\xi)\Big],
\label{eq:Q}
\end{aligned}
\end{equation}
where $m$ is the bin index and $s$ the within-bin flow coordinates, so $\lambda\leftrightarrow(m,s)$. I first pick a bin $m$ with probability $\varpi_m$, draw $s$ from the flow applied to the residual window $y_m(r)$ around $m$, and draw $\xi$ from the discretized conditional posterior of Eq.~\eqref{eq:qe}; see also Fig.~\ref{fig:proposal}.
The proposal includes \emph{defensive} uniform components with weights $\eta=0.1$ and $\eta_e=0.05$, which bound $\pi/Q$ from above \cite{Hesterberg1995defensive}.

\Edelweiss\ selects bins with \emph{$\mathcal F$-statistic} probabilities, which concentrates proposals on bins with unexplained signal.
To do so, I compute the evidence for an additional source in bin $m$,
\begin{equation}
Z_m(r)=\int e^{\Delta\ln L(\theta;r)}\,\pi_m(\theta)\,d\theta
\end{equation}
(with $\pi_m$ the prior restricted to the bin),
as approximated by importance sampling over $S=32$ base flow points per bin. I also replace the costly extrinsic integral $Z_e$ of Eq.\ \eqref{eq:ze} with the proxy $Z_F$ of Eq.~\eqref{eq:zf}:
\begin{equation}
\begin{aligned}
\hat Z_{F,m}(r)&=\frac1S\sum_{i=1}^S\frac{Z_F(\lambda_{m,i};r)\,2^{-3}}{q_\phi(s_{m,i}| y_m(r))},\\
\varpi_m(r)&=(1-\epsilon)\frac{\hat Z_{F,m}(r)}{\sum_{m'}\hat Z_{F,m'}(r)}+\frac{\epsilon}{M},
\end{aligned}
\label{eq:binw}
\end{equation}
with a defensive uniform component $\epsilon=0.05$. Here $s_{m,i}$ is the image under the flow, conditioned on $y_m(r)$, of a base point $\zeta_i$, and $\lambda_{m,i}$ corresponds to $(m,s_{m,i})$. The base points $\zeta_1,\dots,\zeta_S$ are drawn once and fixed, making $\varpi_m$ a deterministic function of $r$, and $Q$ a well-defined density.
For comparison, I also implement \emph{uniform} bin probabilities ($\varpi_m=1/M$): I draw $m$ uniformly, and evaluate the flow only on $y_m(r)$. The $\mathcal F$-statistic scheme costs about 40 times more per iteration on a laptop CPU (less on a GPU), but it needs fewer iterations to find sources and about 40 times fewer to decorrelate their frequency and sky position. I compare the performance of the two schemes in Sec.~\ref{sec:birthtest}.

\paragraph*{Acceptance.}

With equal birth and death probabilities and uniform $p(k)$, the Metropolis--Hastings acceptance probabilities \cite{Metropolis1953equation,Hastings1970monte} of birth, death, and replace are
\begin{align}
\mathcal A_{\rm b}&=\min\big\{1, \ell(\theta^*;r)\big\},\label{eq:birth}\\
\mathcal A_{\rm d}&=\min\big\{1, 1/\ell(\theta_j;r_{-j})\big\},\label{eq:death}\\
\mathcal A_{\rm r}&=\min\Big\{1, \frac{\ell(\theta';r_{-j})}{\ell(\theta_j;r_{-j})}\Big\},\label{eq:replace}
\end{align}
with the \emph{birth weight}
\begin{equation}
\ell(\theta;r)=e^{\Delta\ln L(\theta;r)}\frac{\pi(\theta)}{Q(\theta| r)}.
\label{eq:ell}
\end{equation}
Since source labels are immaterial, births insert sources at uniformly chosen positions, so that the insertion probability $1/(k+1)$ cancels the reverse deletion probability.
No Jacobian is needed, because $\pi$ and $Q$ are densities with respect to the same measure $d\mu$, and the new source is drawn directly in the measure's coordinates \cite{Green1995rjmcmc}.
A birth at $k=K_{\max}$, or any move other than a birth at $k=0$, is rejected.

Death and replace need the value of $Q$ at the existing source parameters $\theta_j$, evaluated on $r_{-j}$: the bin probability $\varpi_m$, the flow density $q_\phi$, and the density of the extrinsic draw from Eq.~\eqref{eq:qe}. These are the exact densities that underlie the proposals, so the chain targets Eq.~\eqref{eq:target} (with the likelihood of Eq.~\eqref{eq:lnl} and the priors of Sec.~\ref{sec:model}) exactly, even if flow and quadrature are inaccurate.

The replace move implements a Metropolis--Hastings independence sampler\footnote{In an independence sampler, the proposal for a variable does not depend on its current value.} \cite{Tierney1994markov,Liu1996metropolized}, which targets the conditional posterior of source $j$ given the other sources and the data, with importance weights proportional to $\ell(\theta;r_{-j})$. 
Neglecting discretization error and the defensive prior components, the extrinsic factor of Eq.~\eqref{eq:Q} equals the conditional posterior of $\xi$ and drops out of $\ell$, so the sampler simplifies to a three-dimensional independence sampler over the intrinsic parameters alone. The importance weights are those of Eq.~\eqref{eq:iw}, computed on the residual $r_{-j}$ instead of the data and divided by the bin probability $\varpi_m$.
The acceptance rate of the replace move and the ESS of these weights both measure how closely $Q$ matches the conditional posterior, but they are different functionals of the weights: for weights $w$ normalized to $\mathbb E_q[w]=1$, the stationary acceptance rate is $\mathbb E[\min(w(X),w(Y))]$ over independent proposal draws $X$ and $Y$, while $\mathrm{ESS}/N_q\to1/\mathbb E_q[w^2]$. When the other sources are well subtracted and the proposal picks the right bin, $r_{-j}$ resembles the single-source data of Sec.~\ref{sec:flow}, and the replace ESS approaches what I measured there.

The refresh move is a replace restricted to $\xi$: it keeps $\lambda_j$ fixed and draws $\xi'$ from $\bar q_e=(1-\eta_e)\,q_e+\eta_e\,\pi_e$, the extrinsic factor of Eq.~\eqref{eq:Q} evaluated on $r_{-j}$. The move is accepted with probability
\begin{equation}
\mathcal A_{\rm e}=\min\bigg\{1,\ \frac{e^{\Delta\ln L(\lambda_j,\xi';r_{-j})}\,\pi_e(\xi')/\bar q_e(\xi'|\lambda_j,r_{-j})}{e^{\Delta\ln L(\lambda_j,\xi_j;r_{-j})}\,\pi_e(\xi_j)/\bar q_e(\xi_j|\lambda_j,r_{-j})}\bigg\}.
\label{eq:refresh}
\end{equation}
Neglecting discretization error and the defensive prior component, $\bar q_e$ is the conditional posterior of $\xi$, so the ratio equals one. In practice, refreshes are accepted 65--75\% of the time.

\paragraph*{Implementation.}
\label{sec:implementation}
The sampler is written in JAX \cite{Bradbury2018jax}, exploiting a number of optimizations that could be developed further.
Each chain stores $K_{\max}$ source slots with an activity mask, so that all arrays have fixed shape, and iterations are vectorized over the slots and over independent parallel chains.
Every iteration computes the same quantities whatever the move (so that chains making different moves share one vectorized computation): the current residual; one proposal, with the templates $H_{+,\times}$ at the proposed $\lambda$; the flow density at source $j$; two extrinsic quadratures; four log-likelihoods, using new and cached templates; with $\mathcal F$-statistic bins, the bin probabilities, which require evaluating the flow and two templates at $64 \times 32$ points.
The extrinsic quadratures use $24\times24\times32$ nodes in $(\chi,\psi,a)$, keeping $\ln Z_e$ accurate to $10^{-2}$ up to $\rho=24$.
In Sec.\ \ref{sec:efficiency} I discuss total computational cost on CPU and GPU.

\section{Source-count probabilities and parameter errors}
\label{sec:diagnostics}

The source-count posterior $P(k| d)$ is the main product of RJMCMC algorithms. I compute it with the fraction of iterations spent at each $k$ and with the more sophisticated \emph{bridge estimator} \cite{Meng1996bridge} based on birth weights and death ratios. The two estimates agree---as they should when the chain mixes across source numbers.
I characterize source-parameter mixing and Monte Carlo errors with autocorrelation times and split-$\hat R$s. To do so I first need to address the label-switching ambiguity, assigning an identity to each source in each sample. Within fixed-$k$ subchains, I label sources by frequency rank (source $i$ has the $i$-th lowest $f_0$), which identifies them when they are well separated in frequency; for full trans-dimensional chains, I adopt Petra relabeling \cite{Johnson2025petra} using the intrinsic parameters only.

\paragraph*{Estimating source numbers.}
\label{sec:bridge}
In each chain $c$, the fraction $f_c(k)$ of post-burn-in iterations spent with $k$ sources is an estimate of $P(k| d)$. I average $f_c(k)$ over the $N$ independent chains, and take the standard deviation of the $f_c(k)$ divided by $\sqrt N$ as the error. Unlike the binomial error of the pooled counts, this error accounts for the autocorrelation of $k$ within each chain.

Birth and death moves yield a second estimator. For a uniform source-count prior $p(k)$, $P(k+1| d)/P(k| d)=R_k\equiv Z_{k+1}/Z_k$, where $Z_k=\int\prod_i\pi(\theta_i)\,L\,d\theta_1\cdots d\theta_k$. Given estimates of the $R_k$, I obtain the $P(k| d)$ by multiplying up and down from the most frequently visited value of $k$, and then normalizing at the end. The errors of the $R_k$ accumulate along the way, so $P(k| d)$ is least certain far from the most frequent $k$. I estimate errors by bootstrapping sets of chains, and measuring $R_k$ from pooled samples for each set.

Now, adding a source $\theta$ to a state with residual $r$ multiplies the likelihood by $e^{\Delta\ln L(\theta;r)}$, so
\begin{equation}
R_k=\mathbb E_{\Pi(\cdot| d,k)}\big[Z(r)\big],\quad Z(r)=\int e^{\Delta\ln L(\theta;r)}\,\pi(\theta)\,d\theta:
\label{eq:rk}
\end{equation}
$R_k$ is the evidence for one additional source, averaged over the posterior of the $k$ sources already present; $Z(r)$ is the single-source evidence of Eq.~\eqref{eq:plam}, evaluated on the residual.
At a birth attempt the sampler draws $\theta\sim Q(\cdot| r)$ and computes the birth weight $\ell(\theta;r)$ of Eq.~\eqref{eq:ell}. Since $\mathbb E_Q[\ell]=Z(r)$, each birth weight is a single-draw importance-sampling estimate of $Z(r)$, so its average over chain states with $k$ sources estimates $R_k$. A similar argument for death attempts shows that the average of $1/\ell(\theta_j;r_{-j})$ estimates $1/R_k$.

Birth weights and death ratios both span many orders of magnitude, so the averages are dominated by a few rare, large terms, which may not be realized by the proposal.
The bridge estimator of Meng and Wong \cite{Meng1996bridge} combines the $n_0$ birth weights and the $n_1$ death ratios as the solution of
\begin{equation}
R_k=\frac{\displaystyle\frac1{n_0}\sum_{i\in\text{births}}\frac{\ell_i}{s_1\ell_i+s_0R_k}}{\displaystyle\frac1{n_1}\sum_{j\in\text{deaths}}\frac1{s_1\ell_j+s_0R_k}},\quad s_a=\frac{n_a}{n_0+n_1},
\label{eq:bridge}
\end{equation}
as found by iteration. This combination has minimum variance for independent draws; for the autocorrelated draws of a chain it remains consistent, and the bootstrap over chains accounts for the correlation in its errors.
Because the $f_c(k)$ and Meng--Wong estimators use chain information differently, their agreement within errors is evidence that a chain is mixing $k$ correctly.

\paragraph*{Monte Carlo parameter errors.}
At fixed $k$, I label sources by increasing $f_0$. For each label and parameter I compute the integrated autocorrelation time $\tau$ \cite{Sokal1997monte}, the effective sample size (the number of retained samples divided by $\tau$), the Monte Carlo standard error of the posterior mean, and the split-$\hat R$ statistic \cite{Gelman1992inference,Vehtari2021rank}, which compares the first and second halves of every chain. Values of $\hat R$ above about 1.01 suggest that chains have not converged or that labels are switching between sources. If label-free summaries such as $P(k| d)$ or the density of sources in $f_0$ agree between chains, then the large $\hat R$ may reflect label switching \cite{Stephens2000label,Jasra2005label} rather than poor mixing between physically distinct configurations; label-free summaries of the joint distribution of frequency and sky position help to tell the two apart.

To use all samples from all $k$ subchains together, I relabel chains with the Petra algorithm \cite{Johnson2025petra}, building a catalog of $K_{\max}$ entries with associated existence probabilities $\gamma_j$. The relabeling uses only the distributions of intrinsic parameters $(f_0,\alpha,\delta)$, and adopts simple Gaussians to model the auxiliary catalog distributions. 

\section{Validation}
\label{sec:validation}

I validate \Edelweiss\ in three steps, each focused on one aspect of the sampler. \emph{Exactness}: the sampler reproduces exact results, such as prior recovery and trans-dimensional Bayes factors, within statistical errors. \emph{Source parameter estimates}: at fixed source number, the sampler matches the posterior means of an independent NUTS reference within $2\sigma$, and produces one- and two-dimensional marginal posteriors that agree visually. \emph{Source recovery}: in two six-source datasets with different source overlaps, the sampler recovers every well-separated source and explores the competing configurations of the merged ones.

\paragraph*{Exactness.} I test that the RJMCMC chain targets the right distribution in four problems with exact answers, with both bin-selection strategies:
\begin{itemize}
\item[(a)] \emph{Prior recovery.} With the likelihood switched off, $\Delta\ln L=0$ and the birth weight of Eq.~\eqref{eq:ell} reduces to $\pi/Q$. The chain must visit every $k\in\{0,\dots,K_{\max}\}$ equally often (I take $K_{\max}=5$), and every parameter of every source must follow its prior. This test is sensitive to errors in the factors of $Q$ and in its evaluation at an existing source in the death move, which would generally bias these distributions. Because the data-informed proposals concentrate on likelihood rather than prior, for the $\mathcal F$-statistic bins I raise the defensive weights to $\epsilon=\eta=\eta_e=0.5$, so that the chains mix in reasonable time.
\item[(b)] \emph{Normalization of $Q$.} In a single bin holding a weak source ($\rho=2.1$), the average of the birth weight over draws $\theta\sim Q(\cdot| d)$ must equal the evidence for one source against none, $\mathbb E_Q[\ell]=Z=\int\pi(\lambda)Z_e(\lambda;d)\,d\lambda$, which I compute independently on a grid. The identity holds if $Q$ is normalized and covers the support of the posterior, and its density is evaluated correctly at every drawn point. Thus this test is sensitive to errors in the normalization and evaluation of the flow density and of the discretized extrinsic conditional.
\item[(c)] \emph{One-bin Bayes factor.} With $K_{\max}=1$, the posterior over $k$ is $P(k{=}1| d)=Z/(1+Z)$, with $Z=\int\pi(\lambda)Z_e(\lambda;d)\,d\lambda$. Therefore $Z/(1+Z)$ must reproduce the chain visit fraction at $k=1$. This tests the birth and death acceptance ratios of Eqs.~\eqref{eq:birth} and~\eqref{eq:death}.  I work in a single bin, and inject a weak source with $\ln Z$ close to zero ($\rho=2.9$, $\ln Z=-0.92$, $P(k{=}1| d)=0.285$) so that the chain jumps often between $k=0$ and 1. I compare with a direct grid integral of $Z$. 
\item[(d)] \emph{Band-level Bayes factor.} Extending test (c) to the full band of $M=64$ bins, I verify that $P(k{=}1| d)=B/(1+B)$, where $B=M^{-1}\sum_mZ_m$ averages the one-bin Bayes factors $Z_m$.
Unlike in (c), births and deaths are proposed with nontrivial bin probabilities $\varpi_m$. I work with noise-only data, and find a realization that contains source-like fluctuations (near segment bins 35 and 80, with a phantom-source posterior probability of 0.38), so again the chain jumps often between $k=0$ and 1.
\end{itemize}
In all cases \Edelweiss\ reproduces direct calculations within $2\sigma$ (see Table~\ref{tab:exact}).
\begin{table*}
\caption{Exactness tests, as performed on the standard $\mathcal F$-statistic sampler, in comparison to uniform bin probabilities. Errors are obtained from the scatter between independent chains (in the normalization test, from $2\times10^5$ draws of $Q$). The one-bin Bayes factor is given for two random seeds. For prior recovery, I divide the prior support of each parameter into eight equiprobable intervals (with equal intervals in $f_0$, $\alpha$, $\sin\delta$, $A$, $\cos\iota$, $\psi$, and $\varphi_0$) and find, in each of 16 chains, the fraction of samples in each interval. I define $z$ as the deviation of the chain-averaged fraction from $1/8$ in units of its standard error from the chain scatter; the $\chi^2/8$ parameter is the mean of $z^2$ over the intervals, and it would be 1.15 on average for a correct sampler.
For each bin-selection scheme, the parameter test pools two runs of 16 chains with different seeds; the source-number test is a separate run, with 16 chains for $\mathcal F$-statistic bins and 8 for uniform bins.}
\label{tab:exact}
\begin{ruledtabular}
\begin{tabular}{llll}
test & expected & $\mathcal F$-statistic bins & uniform bins\\
\hline
prior recovery: $k$ uniform on 0--5 & $P(k)=1/6$ & all $k$s within $0.96\sigma$ (16 chains) & all $k$s within $0.74\sigma$ (8 chains)\\
prior recovery: all seven parameters & $\chi^2/8\approx1.15$ & $\chi^2/8=0.6$--3.1, mean 1.3 & $\chi^2/8=0.2$--2.7, mean 1.0\\
normalization of $Q$ & $\ln Z=-4.311$ & \multicolumn{2}{c}{$\ln\langle\ell\rangle_Q = -4.313\pm0.004$ (one bin)}\\
one-bin Bayes factor, weak source ($\rho=2.9$) & $P(k{=}1| d)=0.2849$ & $0.2851\pm0.0027$ & $0.2860\pm0.0052$\\
 & & $0.2855\pm0.0023$ & $0.2819\pm0.0053$\\
band-level Bayes factor, noise only & $P(k{=}1| d)=0.3796$ & $0.3587\pm0.0125$ ($-1.7\sigma$) & $0.3746\pm0.0144$ ($-0.3\sigma$)\\
\end{tabular}
\end{ruledtabular}
\end{table*}

\paragraph*{Comparison with Hamiltonian Monte Carlo.}
\label{sec:nuts}
No exact analytical reference is readily available for datasets with multiple overlapping sources, so I check against an independent algorithm that targets the same posterior. 
I adopt the No-U-Turn Sampler (NUTS) \cite{Hoffman2014nuts} of NumPyro \cite{Phan2019numpyro,Bingham2019pyro}, a Hamiltonian Monte Carlo method that evolves all source parameters together following the gradient of the log posterior. NUTS can only work with a parameter vector of fixed dimension, so I compare its chains with $k=2$ samples from \Edelweiss.
The NUTS runs compute signals from the full JAXGB parameter vector rather than from the linear decomposition of Eq.~\eqref{eq:linear}; the two constructions agree to $10^{-14}$.
For simplicity, NUTS starts at the injected values of the parameters.
For both samplers, $(\psi,\varphi_0)$ are mapped to the same copy of the two-fold symmetry of Sec.~\ref{sec:extrinsic}.

The test problem includes two sources 3.3 bins apart, with $\rho=12$ and 9.
I run eight \Edelweiss{} chains of 8\,000 iterations each, setting $K_{\max}=4$. The resulting $P(k{=}2| d)$ is 0.56, with the remaining probability distributed among states with spurious weak sources, which fit noise fluctuations far from the injections.\footnote{With uniform $p(k)$, $P(k{=}3| d)/P(k{=}2| d)$ is the Bayes factor for a third source given the two injected ones. Here it happens to be 0.6, because the residual contains source-like noise fluctuations away from the injected sources. For a single source in noise-only data, the Bayes factor has median 0.12, a value set by the amplitude prior, which admits sources down to $\rho\approx3$.}
I use the 27\,000 post-burn-in samples with $k=2$, labeled by $f_0$, to compare with NUTS.
I run eight NUTS chains of 5\,000 trajectories each (plus 2\,000 in warm-up), and tune the target acceptance to 0.95 to minimize the number of divergent trajectories \cite{Betancourt2017conceptual}.
In this problem NUTS mixes slowly, with autocorrelation times of 270--460 iterations for the amplitude and inclination.

\begin{figure*}
\includegraphics[width=\textwidth]{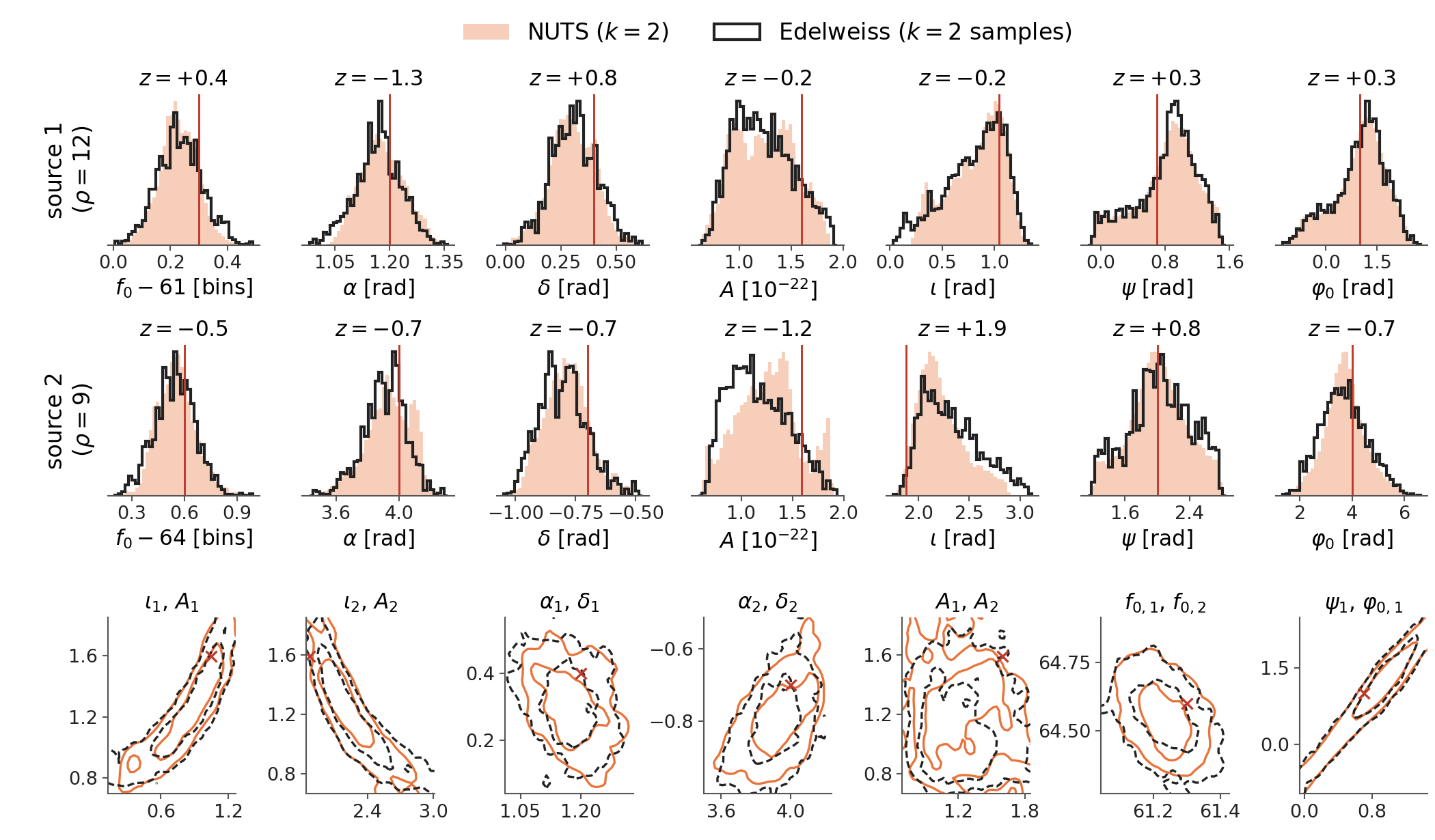}
\caption{\Edelweiss{} posteriors compared to fixed-$k$ Hamiltonian Monte Carlo (NUTS) for two overlapping sources, 3.3 bins apart, with $\rho=12$ and 9. \Edelweiss\ runs eight chains of 8\,000 iterations with $K_{\max}=4$ and finds $P(k{=}2| d)=0.56$; NUTS runs eight chains of 5\,000 iterations fixing $k=2$. Top two rows: marginal posteriors from \Edelweiss's $k=2$ samples (black outlines) and from NUTS (orange area), with injected values shown as red lines. Each panel shows the difference $z$ of the posterior means in units of its standard error from the chain scatter. Bottom: 50\% and 90\% contours of selected pairs of parameters, with subscripts numbering the sources (NUTS solid orange, \Edelweiss\ dashed black).}
\label{fig:hmc}
\end{figure*}

As a first quantitative comparison of the samplers, I compute posterior means across all samples and estimate their standard errors as the scatter of the means of the eight independent chains, then form
\begin{equation}
z=\frac{m_{\rm E}-m_{\rm N}}{\sqrt{\mathrm{se}_{\rm E}^2+\mathrm{se}_{\rm N}^2}},
\end{equation}
where E and N are \Edelweiss{} and NUTS. If both samplers are correct, each $z$ is approximately a standard normal variable. The largest $\lvert z\rvert$ is 1.94 and the root-mean-square value is 0.85. By comparison, for 14 independent standard normal variables the largest $\lvert z\rvert$ is below 2.7 in 90\% of cases, and their root-mean-square value lies between 0.69 and 1.30.
(The comparison is approximate: the $z$ values are not independent because of parameter correlations, and with eight chains the standard errors are themselves uncertain by about 25\%.)
The standard errors $\sqrt{\mathrm{se}_{\rm E}^2+\mathrm{se}_{\rm N}^2}$ are 0.05--0.27 in units of standard deviations of the corresponding parameters, so the test is sensitive to biases of that size, with greatest sensitivity for $\psi$ and $\varphi_0$ and the least for the amplitude and sky position of the weaker source.
Beyond the means, the two-dimensional contours agree visually (Fig.~\ref{fig:hmc}), and for most parameters the Kolmogorov--Smirnov distances are at most 0.08 and the widths agree within 12\%. The exceptions are the sky position, amplitude, and inclination of the weaker source (distances 0.10--0.16, widths within 24\%), where in fact the NUTS chains disagree among themselves, since NUTS explores the amplitude--inclination degeneracy slowly.

As for efficiency, the NUTS run (parallelized over the eight chains) took 16 minutes, yielding a total of 90--150 effective samples for $f_0$, sky position, amplitude, and inclination ($\psi$ and $\varphi_0$ mix very well). The \Edelweiss{} run (also parallelized over chains) took 20 minutes on CPU, yielding a total of 350--1\,900 effective samples for the same parameters, while also sampling $k$. The run used $\mathcal{F}$-statistic bin selection. With uniform bin probabilities, much longer chains were needed to obtain similar numbers of effective samples, albeit with a lower total runtime.

\paragraph*{Multi-source examples.}
\label{sec:examples}
Last, I evaluate \Edelweiss\ on moderately crowded data segments that resemble more closely the actual LISA data.
I consider two datasets: the first with six GBs drawn from the prior (with $\rho=5.5$--14.2), all at least four bins apart; and the second with six GBs drawn from the prior (with $\rho=5.7$--13.2), four of which happen to lie within half a bin of each other near bin 62, so their Fourier-bin clusters merge into a single spectral feature.

\begin{figure*}
\includegraphics[width=0.9\textwidth]{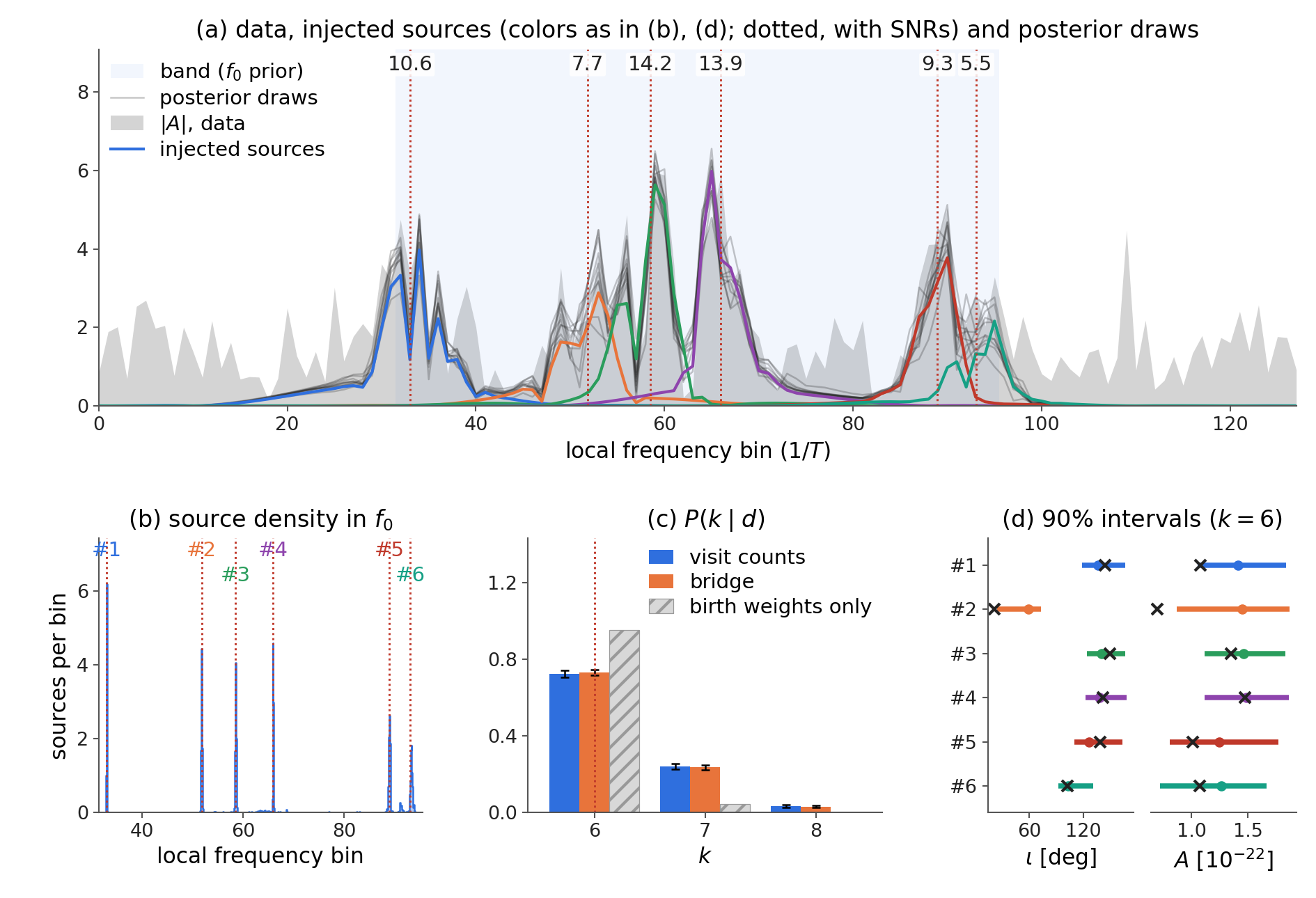}
\caption{\Edelweiss\ analysis of a six-source dataset, merging eight chains of 6\,000 iterations run with $K_{\max}=10$. (a) Whitened data (gray area), injected signals of the individual sources (colored lines, matching labels in panels b and d), ten posterior draws of total signal (dark gray), and injected frequencies (red dotted, labeled by SNR); the shaded region is the band of the $f_0$ prior. (b) Posterior density of sources in $f_0$ at $k=6$, showing injected frequencies (dotted) and $f_0$-rank labels \#1--6. (c) $P(k| d)$ from visit counts, from the bridge estimator of Eq.~\eqref{eq:bridge}, and from birth weights alone. (d) 90\% intervals of inclination and amplitude for each labeled source at $k=6$ (dots: medians, $\times$: injected values).}
\label{fig:example}
\end{figure*}

Figure~\ref{fig:example} shows the analysis of the first dataset. I run eight chains of 6\,000 iterations with $K_{\max}=10$, for a total of 16 minutes on the laptop CPU. Every source is recovered. $P(k| d)$ is 0.72 for the true $k=6$ and 0.24 for $k=7$. The seventh source is weak; in half of the $k=7$ samples it lies within three bins of a loud source (without disturbing it much), and in the other half it is distributed all across the band.
The two $P(k| d)$ estimators, visit counts and bridge sampling, agree within one standard error for every $k$. For $k = 6$, I find $\hat R\le1.09$ for every parameter of the $f_0$-ranked sources, and all 42 posterior means lie within $2.3\sigma$ of the true values. The largest deviations are in the amplitude and inclination of a nearly face-on source with $\rho=7.7$: its posterior extends along the amplitude--inclination degeneracy, and its mean is displaced in that direction. Births and deaths are accepted 4\% of the time, replacements 30\%, and refreshes 67\%. Autocorrelation times are 40--140 at $k=6$, yielding 180--680 effective samples per parameter.

The Petra catalog (Sec.~\ref{sec:diagnostics}) shows five entries with $\gamma \simeq 1$, matching five of the injected sources. The Monte Carlo errors of their posterior means, evaluated from the scatter between chains, are 3--10\% of the posterior widths of $f_0$, sky position, amplitude, and inclination, with $\hat R\le1.06$. Relabeling the samples with a catalog fitted on only half of the chains leaves these estimates unchanged. The sixth source is split between an entry with $\gamma=0.89$ and one with $\gamma=0.11$ two bins lower, which holds a secondary mode in frequency and sky position.

\begin{figure*}
\includegraphics[width=0.9\textwidth]{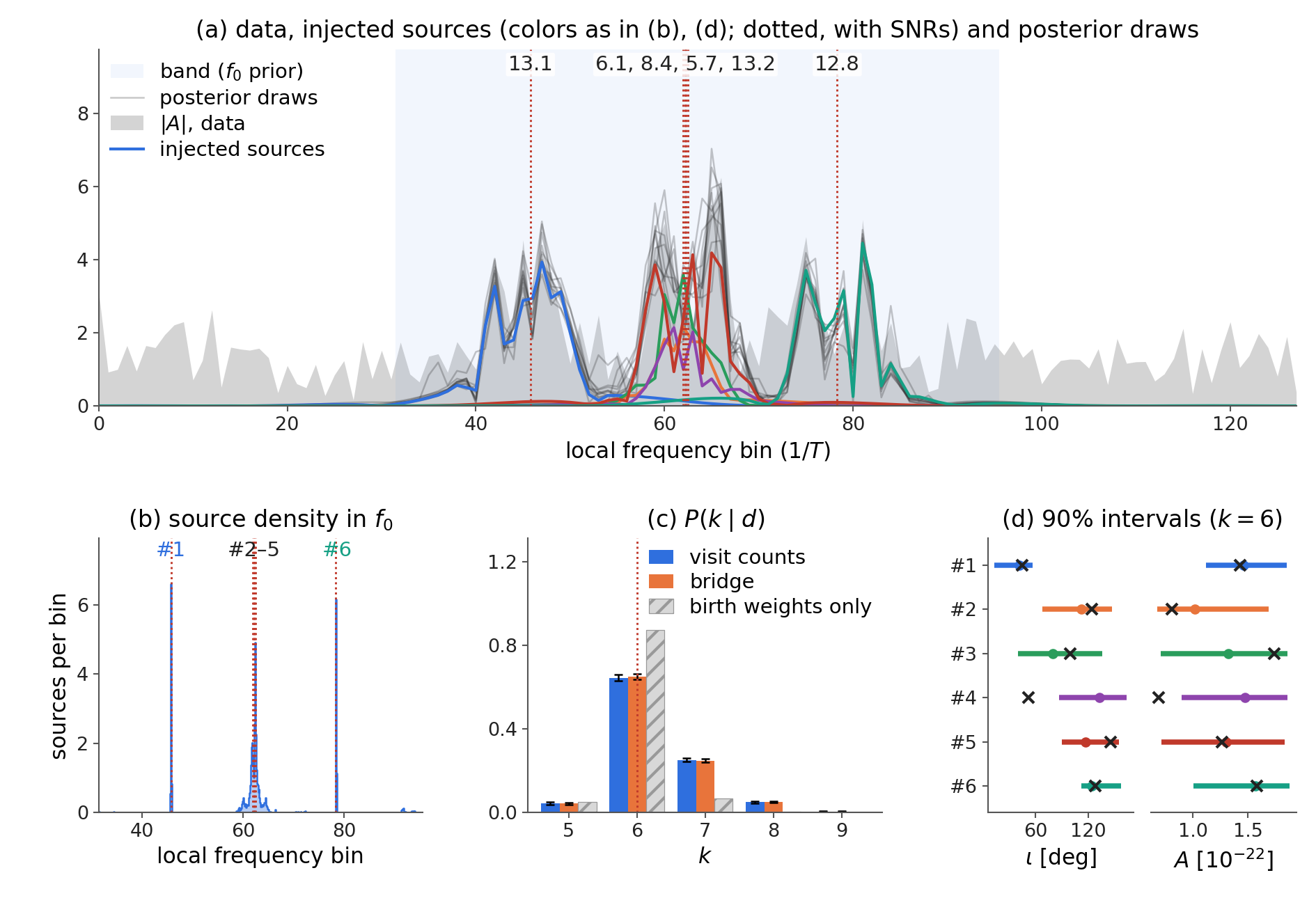}
\caption{As Fig.~\ref{fig:example}, for a six-source dataset in which four GBs are centered within half a bin around bin 62. Plots show the merged results of eight chains of 20\,000 iterations with $K_{\max}=10$.}
\label{fig:overlap}
\end{figure*}

Figure \ref{fig:overlap} shows the analysis of the second dataset.
The posterior draws of the total signal (shown in faint gray) reproduce the data well, but the number of sources is genuinely uncertain: $P(k| d)$ is 0.65 for $k=6$, 0.25 for $k=7$, and 0.04 and 0.05 for $k=5$ and 8. Visit counts and the bridge estimator agree ($0.646\pm0.015$ and $0.650\pm0.013$ for $k=6$), while the birth weights alone give 0.88.\footnote{Birth weights underestimate $R_6$, because most of it is carried by rare six-source states that lack one of the real sources, where a birth restoring that source has a very large weight; such births are too rare to be sampled, while death attempts from the common seven-source states include them.}
This example needs longer chains than the first to explore all modes thoroughly. In a first run of eight chains and 5\,000 iterations, most chains began with one of the overlapping GBs in a southern sky position, even though all injected sources are in the northern sky.\footnote{The secondary mode is an approximate reflection through the ecliptic plane ($\beta\to-\beta$, with a longitude offset below one radian), not the antipodal configuration; most often it involves the weakest source of the cluster ($\rho=6.1$).}
That secondary mode holds $0.12\pm0.02$ of the posterior; different chains left it at different times, yielding a split-$\hat R$ up to 1.36 for the four confused sources (measured at $k=6$ with $f_0$ ordering).
In a 20\,000-iteration rerun, every chain entered and left the southern configuration repeatedly, with split-$\hat R$ up to 1.19 for the confused sources. Part of that excess comes from label switching, since the four overlapping sources exchange $f_0$ ranks during the run.

The Petra catalog places the four confused sources in four main entries: one with $\gamma=1$ at the loudest injected source ($\rho=13.2$), one with $\gamma=0.65$ at the source with $\rho=6.1$, and two with $\gamma=0.99$ and 0.83 in the sky region of the remaining pair ($\rho=8.4$ and 5.7), but displaced in $f_0$ by about one bin up and a third of a bin down. Three broad entries with $\gamma=0.46$, 0.16, and 0.13 collect the sources that come and go; the last holds the southern configuration (with mean $\delta=-0.66$). For the four main entries, Monte Carlo parameter errors are 2--16\% of the posterior widths. The split-$\hat R$ remains high (up to 1.24) because frequency and sky-position exchanges vary across chains, and because of the southern-sky feature. However, label-free summaries such as the number of sources in the confused cluster and its southern fraction have $\hat R\le1.02$.

\section{Efficiency}
\label{sec:efficiency}

Birth proposals first pick a bin, using the $\mathcal F$-statistic evidence proxy, and then draw intrinsic parameters within the bin from the flow of Sec.~\ref{sec:flow}. I investigate the efficiency of both steps by comparing the $\mathcal F$-statistic bin proposal with the minimal uniform-bin alternative, and by comparing intrinsic parameters drawn from the flow and from the prior.
Thus I test four variants: $\mathcal F$-stat/flow, $\mathcal F$-stat/prior, uniform/flow, and uniform/prior. In all four the extrinsic parameters are drawn from their conditional (Sec.~\ref{sec:extdraw}), so that even uniform/prior makes better birth proposals than a full prior draw.
Per iteration, $\mathcal F$-stat/flow is the most efficient: it finds injected sources in the fewest iterations and mixes source number and source parameters most rapidly. However, the computation of $\mathcal F$-statistic bin evidences makes $\mathcal F$-stat/flow about 40 times more expensive than uniform/flow on the Apple M4 Max laptop CPU; on a GPU (NVIDIA A100) the factor falls to about 16 with hundreds of chains, and to 2 with eight chains, since the $\mathcal F$-statistic computation is highly parallel. Uniform/flow is the fastest option for sampling $k$, but it decorrelates the frequency and sky position of sources 40 to 70 times more slowly per iteration, so on the GPU $\mathcal F$-stat/flow is faster for those parameters. The naive options are generally worse by single-digit factors.

\begin{table}[!htbp]
\caption{Performance of the four intrinsic proposals. Cost: wall time per iteration of eight parallel chains on an Apple M4 Max laptop CPU. ``Found'' is the median number of iterations or seconds for chains started at $k=0$ to reach $\ln L$ within 5 of its value at the injected parameters. Acceptance rates are pooled over chains after burn-in. $\tau_k$ and $\tau_\lambda$ are the integrated autocorrelation times of $k$ and of the slowest intrinsic parameter (FFT autocorrelation with Sokal window \cite{Sokal1997monte}), expressed in iterations or in the corresponding wall-clock times on the CPU.
The $P(k_{\rm true}| d)$ row shows visit-count fractions.
Empty entries would be very slow and have not been measured.}
\label{tab:birth}
\begin{ruledtabular}
\begin{tabular}{lcccc}
bins & $\mathcal F$-stat & $\mathcal F$-stat & uniform & uniform\\
parameters & flow & prior & flow & prior\\
\hline \hline
cost [ms] & 153 & 154 & 3.5 & 2.9\\
\hline
\multicolumn{5}{c}{\emph{one source}}\\
found [it] & 2.5 & 70.5 & 76 & 364\\
found [s] & 0.38 & 10.8 & 0.26 & 1.07\\
birth acc. & 0.145 & 0.084 & 0.115 & 0.066\\
replace acc. & 0.333 & 0.017 & 0.031 & 0.010\\
$\tau_k$ [it] & 23 & 72 & 50 & 295\\
$\tau_k$ [s] & 3.6 & 11.1 & 0.17 & 0.86\\
$\tau_\lambda$ [it] & 27 & & 1827 & \\
$\tau_\lambda$ [s] & 4.1 & & 6.4 & \\
$P(k{=}1| d)$ & $0.691(20)$ & $0.655(33)$ & $0.671(2)$ & $0.661(7)$\\
\hline
\multicolumn{5}{c}{\emph{two sources}}\\
found [it] & 16.5 & 438 & 262.5 & 16578\\
found [s] & 2.5 & 67 & 0.91 & 48\\
birth acc. & 0.159 & 0.088 & 0.125 & 0.069\\
replace acc. & 0.312 & 0.013 & 0.032 & 0.010\\
$\tau_k$ [it] & 31 & 87 & 60 & 360\\
$\tau_k$ [s] & 4.8 & 13.3 & 0.21 & 1.05\\
$\tau_\lambda$ [it] & 109 & & 4738 & \\
$\tau_\lambda$ [s] & 16.7 & & 16.6 & \\
$P(k{=}2| d)$ & $0.549(13)$ & $0.549(30)$ & $0.530(4)$ & $0.542(11)$\\
\end{tabular}
\end{ruledtabular}
\end{table}

\begin{table}[!htbp]
\caption{Total computing time on an Apple M4 Max laptop CPU and an NVIDIA A100 GPU, for the four intrinsic proposals of Table~\ref{tab:birth} and the two-source problem. Cost is the wall time per chain-iteration with $N$ chains. $T$ is the estimated wall time for $N$ chains started at $k=0$ to find the sources and then accumulate 1\,000 effective samples of the slowest intrinsic parameter, computed from Eq.~\eqref{eq:runtime} with $\tau_\lambda$ of Table~\ref{tab:birth}, excluding compilation. Empty entries would be very slow and have not been measured.}
\label{tab:gpu}
\begin{ruledtabular}
\begin{tabular}{lcccc}
bins & $\mathcal F$-stat & $\mathcal F$-stat & uniform & uniform\\
parameters & flow & prior & flow & prior\\
\hline \hline
found [it] & 16.5 & 438 & 262.5 & 16578\\
$\tau_\lambda$ [it] & 109 & & 4738 & \\
\hline
\multicolumn{5}{c}{cost [ms]}\\
CPU, $N=8$ & 18.75 & 19.52 & 0.422 & 0.322\\
CPU, $N=64$ & 18.52 & 19.13 & 0.302 & 0.234\\
GPU, $N=8$ & 0.781 & 0.571 & 0.379 & 0.177\\
GPU, $N=64$ & 0.387 & 0.360 & 0.066 & 0.038\\
GPU, $N=512$ & 0.342 & 0.341 & 0.021 & 0.020\\
\hline
\multicolumn{5}{c}{$T$ [s]}\\
CPU, $N=8$ &  2\,130 & &  2\,080 & \\
CPU, $N=64$ &  2\,680 & &  1\,890 & \\
GPU, $N=8$ &  89 & &  1\,870 & \\
GPU, $N=64$ &  56 & &  414 & \\
GPU, $N=512$ &  136 & &  357 & \\
\end{tabular}
\end{ruledtabular}
\end{table}

\paragraph*{Test setup.}
My measurements are based on two datasets: the first contains a single source, with $\rho=10$; the second contains the two overlapping sources studied in the comparison with NUTS, with $\rho=12$ and 9.
All runs evolve eight chains with $K_{\max}=4$.
Efficiency must be evaluated differently during model \emph{assembly}, when a chain must first find all sources, and at \emph{equilibrium}, when a chain must move between values of $k$ and between the configurations of each $k$.
For the former, I deem that a chain has found all sources once $\ln L$ comes within 5 of its value at the injected parameters (this threshold is chosen to lie between equilibrium fluctuations, $< 5$ in 96\% of samples, and the cost of a missing source, $\rho^2/2 \geq 40$).
The median number of iterations needed to reach the threshold across chains is shown in the ``found [it]'' rows of Table \ref{tab:birth}.
For the latter, I start chains at the injected parameters, discard the first 20\% of each chain, and measure the integrated autocorrelation time $\tau_k$ of the number of sources (the number of iterations per effective sample of $k$), as well as $\tau_\lambda$ for the slowest-mixing intrinsic parameter (for $k=1$ and $k=2$ in the two datasets, respectively). The average across chains is shown in the ``$\tau_k$ [it]'' and ``$\tau_\lambda$ [it]'' rows of Table~\ref{tab:birth}.
To compare at equal computing time, I multiply iteration numbers by wall time per iteration.
Table~\ref{tab:birth} also shows birth and replace acceptance rates, as well as the visit-count estimate of $P(k| d)$ (as a check that they agree across variants).

\paragraph*{Performance at assembly and equilibrium.}
\label{sec:birthtest}
Per iteration, $\mathcal F$-stat/flow wins easily, because the combined bin weighting and flow proposal reduce prior volume most efficiently. At assembly, chains find sources within a few iterations; at equilibrium, a third of proposed replacements are accepted. With the naive variant uniform/prior, chains need hundreds of iterations to find one source and more than ten thousand to find two, while only 1\% of replacements are accepted, and $k$ mixes ten times more slowly.
The two mixed variants show that placing a source well is worth more than choosing the bin, at least to estimate source count. Most of the uniform/flow bin proposals are wasted in empty bins, but when the correct bin is selected, the source proposal is generally accurate; as a result, $\tau_k$ is only twice that of $\mathcal F$-stat/flow. The source parameters fare worse: a replace move can relocate a source only when the uniform draw falls in its bin, about once in 64 attempts, so $\tau_\lambda$ is 40 (two sources) to 70 (one source) times that of $\mathcal F$-stat/flow. By contrast, $\mathcal F$-stat/prior usually picks the right bin, but since the posterior fills only a small part of the bin and the sky, few placements are accepted; the resulting $\tau_k$ is three times that of $\mathcal F$-stat/flow. In some runs, the naive options can fail completely, filling up chains with $K_{\max}$ sources that fit fragments of the signal instead of locating true parameters.

The acceptance rate of replace moves is the clearest measure of proposal quality: it is about 1/3 for $\mathcal F$-stat/flow, but ten times less for uniform/flow and 1--2\% for the naive options. The acceptance of births varies much less between variants, because at equilibrium most accepted births add a weak extra source, which any proposal can supply with the help of the extrinsic conditional. During assembly, birth acceptance is misleading because the chain will readily accept new sources that fit noise or a piece of the signal. I therefore judge assembly by the time to reach a converged level of likelihood.

\begin{figure*}
\includegraphics[width=0.75\textwidth]{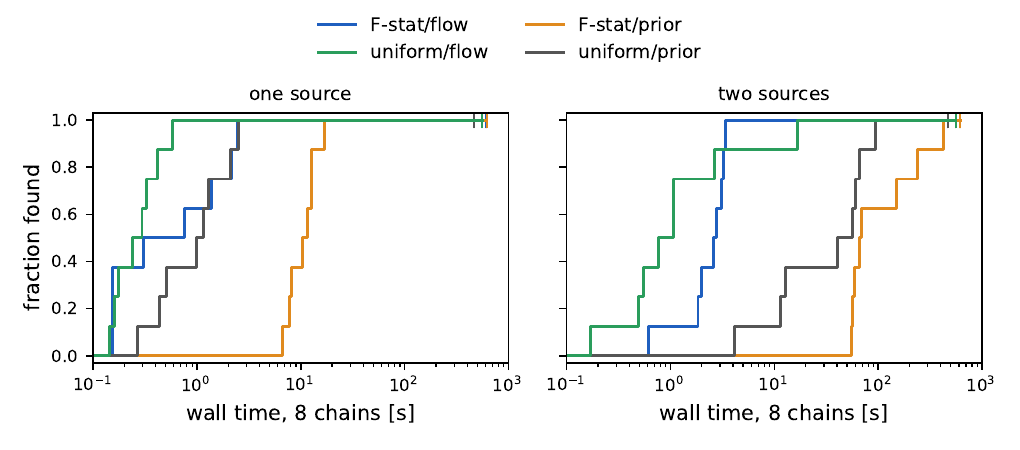}
\caption{Source assembly performance of the four proposal variants, as studied in Sec.\ \ref{sec:efficiency}. The plots show the fraction of the eight chains that have found the sources (with $\ln L$ within 5 of its value at the injected parameters) against wall-clock time. Ticks mark the end of each run.}
\label{fig:birth}
\end{figure*}

The picture changes if performance is measured by wall-clock time, because the $\mathcal F$-statistic probabilities are so expensive: they take 98\% of an $\mathcal F$-stat/flow iteration. On the laptop CPU, uniform/flow finds sources up to three times faster than $\mathcal F$-stat/flow (Fig.~\ref{fig:birth}), and it decorrelates $k$ about twenty times faster, but it decorrelates the intrinsic parameters at the same rate (17~s per effective sample for two sources). The resulting chains contain more repeated states. On a fast GPU, uniform/flow keeps a smaller advantage for $k$, but $\mathcal F$-stat/flow becomes faster for the intrinsic parameters (see Table~\ref{tab:gpu}).
I obtained these results for a small band of 64 bins. In wider bands the $\mathcal F$-statistic probabilities would cost more, but a uniformly chosen bin would hold a source less often, both in proportion to the number of bins; I expect the $\mathcal F$-stat vs.\ uniform bins comparison to hold, but I have not tested it.

\paragraph*{Full-chain performance.}
\label{sec:gpu}
A complete run combines assembly and exploration at equilibrium. 
I estimate the wall time to obtain $N_\mathrm{eff}$ effective samples by running $N$ chains in parallel as 
\begin{equation}
T(N)=\mathrm{cost}(N)\,\big(N\,\text{found} [\text{it}] + (N\,b + N_{\rm eff}) \,\tau_\lambda [\text{it}] \big),
\label{eq:runtime}
\end{equation}
where $\mathrm{cost}(N)$ is the wall time per chain-iteration with $N$ chains, and $b \, \tau_\lambda$ accounts for the burn-in of each chain (I take $b=5$). The estimate combines three separate measurements: $\mathrm{cost}(N)$ from benchmarks, ``found'' from chains started at $k=0$, and $\tau_\lambda$ from the long equilibrium runs of Table~\ref{tab:birth}.
I measured $\mathrm{cost}(N)$ for the four proposal variants on the two-source problem, with $N$ ranging from 8 to 512, on an Apple M4 Max laptop CPU and on an NVIDIA A100 GPU (40~GB, through Google Colab). Table~\ref{tab:gpu} gives $\mathrm{cost}(N)$ alongside the resulting $T$ for $N_{\rm eff}=1\,000$.

On the CPU, cost is almost independent of $N$, and uniform/flow is the fastest variant, delivering 1\,000 effective samples of the intrinsic parameters in 32 minutes with $N=64$, against 35 minutes with $N=8$ for $\mathcal F$-stat/flow. On the GPU, many chains can share vectorized operations, so cost falls as chains are added until the device is filled, although each new chain incurs its own burn-in. The $\mathcal F$-stat variants gain the most, and $\mathcal F$-stat/flow becomes the fastest, delivering 1\,000 effective samples in 56 seconds with $N=64$, against 6 minutes with $N=512$ for uniform/flow.
The one-time compilation overhead of 20--60~s on the GPU is not included.

\section{Conclusions}
\label{sec:discussion}

\Edelweiss\ is a new RJMCMC sampler for the LISA GB problem. It works in a narrow band in the frequency domain, and evolves chains using birth, death, replace, and refresh proposals. The proposals are factorized by exploiting the structure of the signal.
The intrinsic parameters $(f_0,\alpha,\delta)$ are drawn using a normalizing flow conditioned on the current data residual, trained on single-source simulations with $f_0$ limited to a one-bin bandwidth, and translated in frequency across the band. The extrinsic parameters $(A,\iota,\psi,\varphi_0)$ are then drawn from a discretization of their conditional posterior, with density known exactly. The $f_0$ bin selection is weighted by a proxy of the marginal in-bin likelihood, obtained by integrating over flow draws and over the complex extrinsic amplitudes. The proposals are then accepted or rejected \emph{\`a la} Metropolis--Hastings with the exact likelihood.

I tested a laptop-scale prototype of the algorithm: one year of data, a band of 64 bins at 1~mHz, known stationary noise, and a fixed $\dot f$. For single sources the flow reaches a median $\mathrm{ESS}/N_q$ of 0.34, and its reweighted posteriors are calibrated in all seven parameters. The sampler reproduces the prior when the likelihood is switched off, as well as exact Bayes factors for source existence, within their errors. For two overlapping sources the posterior over all fourteen parameters is consistent with an independent NUTS reference, and \Edelweiss\ yields several times more effective samples per parameter in the same runtime.
\Edelweiss\ recovers every isolated source in two datasets of six GBs and explores competing configurations for a merged cluster of four GBs, providing existence probabilities; visit counts and bridge estimates agree on the source-number posterior, which is evidence that the chains mix in $k$.

I measured efficiency on two small datasets, one with a single source ($\rho=10$) and one with the two overlapping sources of the NUTS comparison ($\rho=12$ and 9), starting chains at $k=0$ to time source finding and at the injected parameters to time mixing.
Per iteration, drawing the intrinsic parameters from the flow rather than from the prior finds sources 5 to 60 times sooner and shortens the autocorrelation time of $k$ three- to sixfold; it also raises the acceptance of replace moves by 3 to 24 times. On the laptop CPU, the flow adds at most 20\% to the cost of an iteration, so the gain carries over to computing time.
Weighting frequency bins by the $\mathcal F$-statistic evidence rather than uniformly finds sources 16 to 30 times sooner, halves the autocorrelation time of $k$, and decorrelates frequency and sky position 40 to 70 times faster per iteration, but each iteration costs about 40 times more on the CPU, so the two schemes are comparable for the intrinsic parameters ($\sim$ 1\,000 effective samples in 32 and 35 minutes for uniform and $\mathcal{F}$-statistic bins).
On an A100 GPU the $\mathcal F$-statistic computation is vectorized across chains, and the cost ratio falls to 6 with 64 chains and to 16 with 512, so that the fastest configurations yield 1\,000 effective samples in 56~s for $\mathcal{F}$-statistic bins (64 chains) and in 6 minutes for uniform bins (512 chains).

Data-informed birth proposals are common in trans-dimensional GB samplers, but the combination discussed here is novel. GBMCMC draws births from $\mathcal F$-statistic maps and from earlier catalogs \cite{Littenberg2020global}, and samsara++ chooses a bin by the excess power of the residual, draws amplitude and phase around their matched-filter values, and takes the sky position and orientation from the prior \cite{ValbusaDallArmi2026samsara}. Sasli \textit{et al.} \cite{Sasli2026learned} instead fit an unconditional flow to source parameters in the running chain. They note that the ideal birth proposal is proportional to $\pi(\theta)\,L(\theta_1,\dots,\theta_k,\theta)/L(\theta_1,\dots,\theta_k)$, which depends on the current state, so that a flow that is not conditioned on the data can match it only on average over states; accordingly, their flows speed up mixing at equilibrium but not the assembly of the model.

For Gaussian noise, the likelihood ratio is $e^{\Delta\ln L(\theta;r)}$ as in Eq.~\eqref{eq:dlnl}, so the ideal proposal is the posterior of one source in the residual $r$; \Edelweiss\ approximates it with the flow for the intrinsic parameters and with a discretized conditional posterior for the extrinsic ones. Because the flow is conditioned on the residual, it helps during assembly as well as at equilibrium (Table~\ref{tab:birth}), and because it is trained in advance on simulations, it needs no data-specific adjustment.

Amortized multi-source methods rely on a neural network for the entire problem. They return source number and posteriors directly from the data. Delmond \textit{et al.}\ learn all eight parameters for one or two sources \cite{Delmond2026npe}; SlotFlow-GB estimates the number of sources and a marginal posterior for each in one network evaluation \cite{Houba2026slotflowgb}; Sartor and Mentasti learn the joint posterior of a fixed number of sources per frequency band \cite{Sartor2026joint}.
These methods return posteriors in a fraction of a second per frequency band, but their accuracy falls as sources are added or brought closer. Delmond \textit{et al.} find that source-pair posteriors are broadened or biased at separations of 0.2~$\mu$Hz; SlotFlow-GB can merge sources in close pairs that could be separated by Bayesian evidence; and Sartor and Mentasti obtain $f_0$ posteriors twice as wide as those of reference MCMC chains in eight-source datasets with $\rho=7$--15.
The authors of all three methods offer their posteriors as proposals or starting points for MCMC; indeed, a multi-source posterior (with computable density) would be a natural joint proposal for clusters of sources within \Edelweiss.

The four extrinsic parameters are treated differently in each of these contributions. Delmond \textit{et al.} find that learning the four linear amplitudes rather than the physical parameters reduces posterior accuracy. Sartor and Mentasti adopt the circular amplitudes as flow coordinates, with the advantage that the two posterior copies in $(\psi,\varphi_0)$ coincide. SlotFlow-GB learns the two copies directly. 
\Edelweiss\ does not learn the distributions of extrinsic parameters, but uses the extrinsic marginal likelihood to reduce the NPE flow to three dimensions, and draws the extrinsic parameters from their discretized conditional posterior.

The \Edelweiss\ proposal is also independent of the move structure in which it is used. In samsara \cite{Astorino2026samsara}, the rates of the continuous-time birth--death process involve the density of the birth proposal, while the trans-dimensional sequential Monte Carlo of Demasi and Del Pozzo \cite{Demasi2026smc} draws births from the prior, which its authors identify as its main inefficiency. Either could adopt the \Edelweiss\ proposal as it stands, as could Eryn \cite{Karnesis2023eryn}, the ensemble reversible-jump sampler of the Erebor global fit \cite{Katz2025erebor}. Under the tempered likelihoods used there, the extrinsic conditional can still be computed by the same quadrature, with $\Delta\ln L$ scaled by the inverse temperature, while the flow becomes less accurate but remains a valid proposal.

Future work should characterize \Edelweiss\ more fully, and could extend it in a number of directions.
\begin{itemize}
\item The current flow architecture is meant as a proof of principle, and it can be optimized. Larger networks or longer training may improve the ESS, and they may be required in larger bands centered at higher frequencies.
Doppler modulation spreads a source over about $\pm f_0 T \times 10^{-4}$ bins, about three at 1~mHz in one year but 30 at 10~mHz and four times more in four years, so the flow window and the embedding input must grow with $f_0$ and $T$. At higher frequencies $\dot f$ would also become a fourth flow parameter. Each observation duration would require retraining.
\item The flow was trained on sky-averaged SNRs of 5--15, and the extrinsic quadrature is accurate up to $\rho=24$, but resolvable GBs reach SNRs of several hundred. Posterior widths scale as $1/\rho$, so at $\rho\sim100$ the intrinsic posterior is about ten times narrower in each dimension than in training, and the $24\times24\times32$ cells no longer resolve the extrinsic conditional. Both components would remain valid proposals, but their efficiency would fall; covering the full SNR range requires training over a wider amplitude prior and quadrature grids that adapt to the width of the extrinsic posterior.
\item The flow could be trained on windows that contain additional, partially subtracted sources; it would remain a valid proposal and could be more accurate in crowded bands. Additional moves that split or merge sources, or joint proposals for pairs, would help where sources overlap.
\item Because the flow serves only as a proposal, a change of source prior requires no redesign or retraining of the flow: for independent source priors at fixed population hyperparameters $\Lambda$, the new prior simply replaces $\pi$ in the birth weight, provided that $Q$ covers its support. The priors of a joint fit of resolved sources and population \cite{Toubiana2026population,Criswell2026population,Renzini_inprep}, which may couple the sources or their number through $\Lambda$, enter instead through the joint prior ratio $p(k+1,\theta_1,\dots,\theta_k,\theta^*|\Lambda)/p(k,\theta_1,\dots,\theta_k|\Lambda)$ in the acceptance probability.
\item Since the linear structure of the signal holds for any Gaussian noise covariance, the treatment of extrinsic parameters carries over to correlated or cyclostationary noise \cite{Digman2022timevarying}, and to noise parameters sampled jointly with the sources \cite{Littenberg2023prototype}. For noise that varies slowly in time, a natural representation is a basis of orthogonal wavelets such as the Wilson--Daubechies--Meyer transform \cite{Necula2012transient,Cornish2020timefrequency,Cornish2026nonstationary}; the overlaps and Gram matrix of Eq.~\eqref{eq:zrho} would then be computed in that basis. In all cases, the flow would be conditioned on data whitened by the current noise model.
\item Finally, a full analysis would run many bands in parallel, with overlapping data segments to handle sources near the boundaries \cite{Littenberg2020global}; the current JAX implementation of \Edelweiss\ will facilitate this extension.
\end{itemize}

Extended in this fashion, \Edelweiss\ could play a useful role in the LISA Galactic-binary analysis, as a sampler of its own, or inside the pipelines that exist today.

\begin{acknowledgments}
I am grateful to all members and guests of the ETH Zurich gravitational-physics group (Polygrav) for insight, inspiration, and support, as well as to the participants of \emph{LISA Without Frontiers} (Sexten Center for Astrophysics, January 2026), of the \emph{AI for Gravitational Waves Workshop} at CERN (May 2026), and of the Galileo Galilei Institute program \emph{Listening to the Cosmos: New Frontiers in Gravitational Wave Physics} (Florence, August--September 2026).
I benefited from extensive comments and suggestions from Niklas Houba, and from informative discussions with Patrick Meyers, Arianna Renzini, Stanislav Babak, Lorenzo Speri, Alvin Chua, Aaron Johnson, Katerina Chatziioannou, Maximilian Dax, and Stephen Green.
I used the Claude Code agent (Opus 5.5) for code generation, symbolic manipulation, copy editing, and literature searches.
\end{acknowledgments}

\vspace{12pt}

\appendix*

\section{Density of the discretized extrinsic proposal}
\label{app:qe}

Let $\chi_i$ and $a_l$ denote the Gauss--Legendre nodes and $\psi_j$ the midpoint-rule nodes on $[0,\pi/2)$, with cells $C_\nu$, $\nu=(i,j,l)$, $C_{ijl}=[\chi_i^-,\chi_i^+)\times[\psi_j^-,\psi_j^+)\times[a_l^-,a_l^+)$ bounded by the midpoints between nodes and by the prior edges; since the cells are half-open, they do not overlap. With $W_\nu$ the product of quadrature weights and $z_\nu=z(\chi_i,\psi_j)$, the cell probabilities are
\begin{equation}
P_\nu=\frac{W_\nu\,e^{-\frac12a_l^2\rho_{\rm ref}^2(\chi_i,\psi_j)}\,I_0\big(a_l\lvert z_\nu\rvert\big)}{\sum_{\nu'}W_{\nu'}\,e^{-\frac12a_{l'}^2\rho_{\rm ref}^2(\chi_{i'},\psi_{j'})}\,I_0\big(a_{l'}\lvert z_{\nu'}\rvert\big)},
\end{equation}
and their denominator is the quadrature estimate of $Z_e$ up to the prior volume. A draw picks $\nu$, then $(\chi,\tilde\psi,a)$ uniformly in $C_\nu$, then $\tilde\varphi$ from $\mathrm{vM}(-\arg z_\nu,\,a\lvert z_\nu\rvert)$ with the drawn $a$, and finally applies $(\tilde\psi,\tilde\varphi)\to(\tilde\psi+\pi/2,\tilde\varphi+\pi\bmod2\pi)$ with probability $\frac12$. A point $(\chi,\psi,a,\varphi_0)$ with $\psi\in[0,\pi)$ has the unique preimage $\tilde\psi=\psi\bmod\pi/2$, $\tilde\varphi=\varphi_0-\pi\lfloor2\psi/\pi\rfloor\bmod2\pi$, so its density is the product of $\frac12$, $P_\nu$, $1/V_\nu$, and the von Mises density of Eq.~\eqref{eq:qe}. The density is positive everywhere in the prior support, and the mixture with $\pi_e$ in Eq.~\eqref{eq:Q} bounds $\pi_e/[(1-\eta_e)q_e+\eta_e\pi_e]$ by $1/\eta_e$. The von Mises draws use the rejection algorithm of Ref.~\cite{Best1979efficient}, which samples the density exactly. As in Eq.~\eqref{eq:qe}, $z_\nu$ is evaluated at the node of the cell, not at the drawn point; it sets the mean direction and, with the drawn $a$, the concentration.

\bibliography{references}

\end{document}